\documentclass[11pt]{article}
\usepackage[utf8]{inputenc}
\usepackage{lipsum}
\usepackage{fullpage}
\usepackage[numbers,sort&compress]{natbib}
\usepackage[normalem]{ulem}
\usepackage{geometry}
\usepackage{amsmath,mathrsfs,amsbsy,color,graphicx,bm,amsthm,amsfonts,dsfont,mathtools}
\usepackage{xcolor}
\usepackage{qcircuit}
\usepackage{physics}
\usepackage{amsmath,amssymb, amsthm}
\usepackage{bm}
\usepackage{graphicx}
\usepackage{braket,dsfont}
\usepackage{color}
\usepackage[10pt]{moresize}
\usepackage{mathrsfs}
\usepackage{multirow}
\usepackage{hyperref}
\usepackage{changes}
\usepackage{mathdots}
\usepackage{tikz}
\usetikzlibrary{arrows.meta,decorations.pathreplacing}

\newtheorem{theorem}{Theorem}
\newtheorem{lemma}{Lemma}

\newtheorem{definition}{Definition}
\newtheorem{proposition}{Proposition}

\newcommand{\SO}{\mathrm{SO}}
\newcommand{\Cl}{\mathrm{Cl}}
\newcommand{\F}{\mathbb{F}}
\newcommand{\Pa}{\mathrm{P}}
\newcommand{\RoM}{\mathcal R}

\title{Exponential gaps and adaptivity--magic tradeoffs in distinguishing magic-free states}
\author{Guoding Liu \thanks{Center for Quantum Information, Institute for Interdisciplinary Information Sciences, Tsinghua University, Beijing, \texttt{lgd22@mails.tsinghua.edu.cn}} \and Jonas Helsen \thanks{Centrum Wiskunde \& Informatica (CWI) and QuSoft, Amsterdam, \texttt{jonas@cwi.nl}}\and Ludovico Lami \thanks{Scuola Normale Superiore, Piazza dei Cavalieri 7, 56126 Pisa, Italy, \texttt{ludovico.lami@gmail.com}}}
\date{\today}

\begin{document}

\maketitle

\begin{abstract}
It is known that distinguishing quantum states can require resources such as entanglement or magic, even when preparing these states does not. For magic, this separation has thus far been qualitative, and it is unclear \emph{how much} magic is needed to distinguish magic-free states. Here we ask a strong version of this question, namely whether magic-free states can require an \emph{extensive} amount of magic to distinguish, and how adaptivity affects this requirement. To answer these questions, we construct two orthogonal $n$-qubit mixed stabilizer states that are perfectly distinguishable by unrestricted measurements, yet have distinguishability $\exp[-\Theta(n)]$ under arbitrary adaptive stabilizer operations. The key ingredient is representing an adaptive stabilizer measurement as a tree and showing that distinguishability reliably shrinks when moving from two nodes to their parent. Using the robustness of magic, we also show that $\Theta(n)$ $T$ gates are both necessary and sufficient for constant distinguishability in Clifford+$T$ circuits, using both adaptive and non-adaptive stabilizer measurements. Extending this construction yields a single family of orthogonal mixed stabilizer states that exponentially separates non-adaptive stabilizer, adaptive stabilizer, and unrestricted quantum measurements. In suitable regimes, this family exhibits an explicit adaptivity--magic tradeoff. Non-adaptive Clifford+$T$ circuits require a linear number of $T$ gates for constant distinguishability, whereas adaptive Clifford+$T$ circuits with only one mid-circuit measurement reduce the optimal $T$-gate cost to sublinear in $n$. Our results naturally enable using magic-free encoding states to certify extensive magic resources. Combining our two-state encoding with classical error-correcting codes yields a set of $2^{\Theta(n)}$ mixed stabilizer states whose pairwise distinguishability under adaptive stabilizer operations is only exponentially small.
\end{abstract}

\section{Introduction}
Magic, or nonstabilizerness, is the essential resource that elevates stabilizer operations to universal quantum computation~\cite{Bravyi2005Clifford}. It is well known that these operations admit efficient classical simulation on stabilizer inputs~\cite{gottesman1998heisenberg}. Moreover, quantum error-correcting codes often support transversal implementations of Clifford gates~\cite{Bombin2006Topological}, making stabilizer operations ``easy'' in at least two important contexts. This motivated the formalization of a resource theory of magic~\cite{Veitch2014stabilizer,Howard2017RoM}, which treats stabilizer operations and mixed stabilizer states as \emph{free} and quantifies the non-Clifford resources required for state transformation.

The subject of this paper is a curious phenomenon at the intersection of resource theory and state discrimination. One can consider the task of preparing states with free operations, and one can consider the task of distinguishing unknown states with free operations. However, it turns out that being able to prepare states for free does not guarantee that they can be distinguished by those same free operations.

This distinction between preparation and discrimination is well established in entanglement theory. The phenomenon of ``nonlocality without entanglement'' shows that orthogonal product states cannot always be perfectly distinguished by local operations and classical communication (LOCC)~\cite{Bennett1999nonlocality}. The primitive of quantum data hiding further makes this separation extensive: two bipartite states can be perfectly distinguishable by global measurements while their LOCC distinguishability decays exponentially with the number of qubits~\cite{Terhal2001HidingBits,DiVincenzo2002hiding}. In this original protocol is entangled and cannot be prepared by LOCC. Since then a central goal has been to achieve exponentially small LOCC distinguishability using only (orthogonal) separable states. Eggeling and Werner~\cite{Eggeling202DataHiding} first constructed separable hiding states (i.e. states with small LOCC distinguishability) with a small nonzero global error, and recent constructions achieve exact orthogonality~\cite{Ha2025OrthogonalSeparable,Mele2025Optimising,Ha2025TwoQubitHiding}.
The maximal ratio between global and restricted distinguishability, known as the data-hiding ratio~\cite{Matthews2009Distinguishability}, has also been quantified for LOCC~\cite{Lami2018Hiding} and local measurements without communication~\cite{Correa2022Maximal}, with recent work establishing exact ratios for LOCC and separable measurements, and asymptotically sharp ratios for
local measurements without communication~\cite{LiShi2026Global,Li2026Optimal}.
Analogous hiding phenomena also appear in continuous-variable systems under locality constraints and Gaussian measurements~\cite{Lami2021CVDataHiding,sabapathy2021bosonicdatahidingpower,wang2025gaussianquantumdatahiding}.

Besides the separation between free operations and unrestricted measurements, adaptivity also plays an important role in state discrimination. In entanglement theory, adaptivity allows one party to choose a measurement basis based on another party's outcome through classical communication, enabling LOCC to strictly outperform non-adaptive local measurements on twisted product states~\cite{BerryGroisman2001Nonlocal}. This separation can even be exponentially large~\cite{Konig2007Accessible}. Moreover, as exhibited by the the double-trine product-state ensemble, there is also a strict hierarchy among non-adaptive local, LOCC, and global measurements~\cite{Chitambar2013detection}. Together, these results show that resource-free states can separate non-adaptive free operations, adaptive free operations, and unrestricted measurements into a three-tier hierarchy.

Whether an analogous quantitative hierarchy governs the resource theory of magic is a natural question, but has only recently begun to be explored. Kwon~\cite{kwon2026testingnonstabilizernessstabilizerstates} constructed orthogonal stabilizer-state ensembles that cannot be perfectly distinguished by stabilizer operations and showed that such discrimination gaps can certify magic and lower-bound the robustness of magic using only stabilizer encoding. In parallel, Stratton et al.~\cite{stratton2026quantumstatediscriminationstabilizer} compared fixed and adaptive stabilizer circuits, obtaining analytical discrimination results for single-qubit inputs assisted by a single ancilla.

However, these works only establish a constant gap away from perfect discrimination, and it remains unclear whether the separation can grow with the system size. In particular, achieving an \emph{exponential} suppression of distinguishability against arbitrary adaptive stabilizer operations is needed both for \emph{data hiding} against low-magic adversaries and for certifying \emph{extensive} magic resources rather than a constant amount of magic. One obstacle to analyzing this question is that adaptivity changes the structure of stabilizer measurements. While a non-adaptive measurement is restricted to a single stabilizer group, an adaptive one can branch across incompatible stabilizer groups, potentially mimicking the effect of nonstabilizerness. Meanwhile, although adaptive stabilizer measurements are free in the resource theory of magic, they are costly in real hardware. This motivates a clearer characterization of the power of adaptive stabilizer measurements. In particular we would like to know whether they can be exponentially separated from both non-adaptive stabilizer and unrestricted measurements, and how adaptivity changes the amount of magic needed for discrimination.

\textbf{Results}: Here, we resolve these questions and establish exponential distinguishability separations among non-adaptive stabilizer, adaptive stabilizer, and unrestricted quantum measurements. Our central result is bounding the adaptive stabilizer distinguishability of two orthogonal $n$-qubit \emph{mixed stabilizer} states $\rho_b^{(n)} = 2^{-n}\left[I+(-1)^b h^{\otimes n}\right]$ for even $n$, where $h = \frac{X+Y+Z}{\sqrt{3}}$ and $b\in\{0,1\}$. Their orthogonality admits perfect discrimination by unrestricted measurements. Meanwhile, the Pauli expansion of $h^{\otimes n}$ contains all $3^n$ full-weight Pauli operators, allowing us to restrict the non-adaptive stabilizer measurement distinguishability to $O((2/3)^{n/2})$ through a counting argument. We also show this bound is achievable. To tackle adaptive measurements, which lack the structure of a single stabilizer group, we represent the measurement process as a tree of sequential Pauli measurements~\cite{Heimendahl2022SO} and analyze it through a backward contraction, proving that the distinguishability of $\rho_b^{(n)}$ under arbitrary adaptive stabilizer operations is bounded by $(8/9)^{n/4}$. This contraction is the most technically sophisticated argument in the paper, and we expect it to be broadly useful in establishing distinguishability bounds for adaptive stabilizer measurements. By bounding the distinguishability enhancement via the robustness of magic and giving an explicit protocol, we further show that achieving constant distinguishability requires $\Omega(n)$ $T$ gates even with adaptive Clifford+$T$ circuits, while $O(n)$ $T$ gates suffice non-adaptively.

In a second result we use the $3m$-qubit Pauli-label encoding from Ref.~\cite{Konig2007Accessible} to separate non-adaptive from adaptive stabilizer measurements. The first $2m$ qubits store a classical label $s$ specifying a full-weight Pauli observable $P_s\in\{X,Y,Z\}^{\otimes m}$, and the remaining $m$ qubits encode a bit $b\in\{0,1\}$ in the eigenspace of $P_s$ with eigenvalue $(-1)^b$. An adaptive receiver can read $s$ first and then measure $P_s$ to recover $b$ perfectly using one mid-circuit measurement. In contrast, we show that any non-adaptive stabilizer measurement is at best equivalent to reading $s$ and measuring one fixed commuting Pauli group on the remaining qubits. Because this group contains at most $2^m$ elements while $P_s$ spans $3^m$ observables, a fixed measurement succeeds only for an exponentially small fraction of labels, restricting the non-adaptive distinguishability to $\Theta((2/3)^m)$.

Combining these two state families via a parity encoding $\Omega_b^{(m,n)} = \frac{1}{2}\sum_{a=0}^1 \sigma_a^{(m)}\otimes\rho_{a\oplus b}^{(n)}$ yields an $N$-qubit ($N = 3m+n$) protocol that cleanly separates the three aforementioned measurement classes. Their optimal distinguishability is $\exp[-\Theta(m+n)]$ under non-adaptive stabilizer measurements and $\exp[-\Theta(n)]$ under adaptive ones, yet unrestricted measurements distinguish them perfectly. A choice $m=n$ establishes exponential separations between the three measurement classes. We then determine the magic resource costs for constant distinguishability. By bounding the distinguishability enhancement via the robustness of magic and providing explicit protocols, we show that $\Theta(m+n)$ and $\Theta(n)$ $T$ gates are necessary and sufficient for constant distinguishability using non-adaptive and adaptive stabilizer operations, respectively. Choosing $m = n^2$ then reveals that adaptivity reduces the necessary magic from a linear to a sublinear scaling.

Our bounds enable applications in quantitative magic certification and quantum data hiding. A verifier can prepare $\rho_b^{(n)}$ without magic and ask a device to recover the uniformly chosen bit $b$. Any success probability exceeding $1/2$ by a fixed positive amount certifies an $\Omega(n)$ $T$-gate capacity in the device. Conversely, the discrimination bias remains exponentially small if the device is supplied with only $o(n)$ $T$ gates. Furthermore, by concatenating our two-state construction with a good classical error-correcting code, we generate $2^{\Theta(n)}$ orthogonal mixed stabilizer states. This expands the hidden message to a linear number of bits, establishing a constant-rate, magic-free data-hiding protocol against arbitrary adaptive stabilizer operations.

\section{Preliminaries}
We begin by recalling some basic notation and definitions.
We consider an $n$-qubit system, with system dimension $d = 2^n$. The $n$-qubit Pauli group $\Pa_n$ is given by $\{\pm 1, \pm i\}\times \{I, X, Y, Z\}^n$. After taking a quotient of the center $\{\pm 1, \pm i\}$, the $n$-qubit projective Pauli group is given by $\overline{\Pa}_n = \{I, X, Y, Z\}^n$. We use $P\in \Pa_n$ to denote a Pauli operator and $[P]\in \overline{\Pa}_n$ to denote a Pauli operator equivalence class after the phase quotient. The $n$-qubit Clifford group is the normalizer of the Pauli group, $\Cl_n = \{C\in \mathrm{U}(2^n), C\Pa_n C^{\dagger} = \Pa_n\}$. Correspondingly, the action of a Clifford gate on the projective Pauli operator is defined by $C[P]C^{\dagger} = [CPC^{\dagger}]$.

We recall the definition of stabilizer operations~\cite{Heimendahl2022SO}:
\begin{definition}[Stabilizer operation]\label{def:SO}
A quantum channel taking $n$ input qubits to $m$ output qubits is a stabilizer operation if it is composed of the following fundamental operations:
\begin{enumerate}
\item preparation of qubits in stabilizer states,
\item application of Clifford unitaries,
\item Pauli measurements, and
\item discarding of qubits.
\end{enumerate}
\end{definition}
Note that this definition allows for adaptivity, previous measurement outcomes can be used for arbitrary classical postprocessing and provide feedback on the following operations. The set of all (adaptive) stabilizer operations is denoted by $\SO_{n,m}$ with $\SO_{n} \coloneqq \SO_{n,n}$. Here, we omit the subscript $n$ and write it as $\SO$ when the context is clear.

A stabilizer operation is non-adaptive if the sequence of quantum operations does not depend on previous measurement outcomes. Such an operation may use arbitrary input-independent stabilizer ancillas, Clifford unitaries, pre-determined mid-circuit Pauli measurements, and qubit discarding. Measurement outcomes may be used for arbitrary final classical postprocessing, but not to control subsequent quantum operations. We will use the notation $\Cl$ to denote non-adaptive stabilizer operations.

We now introduce the distinguishability under three different measurement strategies. Consider two states $\rho_0$ and $\rho_1$ generated with equal probability. It is known that their trace distance $D(\rho_0,\rho_1)$ quantifies the optimal discrimination probability, assuming no restriction on the possible measurements:
\begin{align}\label{eq:TVdistance}
D(\rho_0,\rho_1) &= \frac{1}{2}\Vert\rho_0-\rho_1\Vert_1 = \max_{\{E_y\}}\frac{1}{2} \sum_y\abs{\tr\left[E_y(\rho_0-\rho_1)\right]};\\
p_{\rm succ}(\rho_0,\rho_1) &= \frac{1}{2} \left(1+D(\rho_0,\rho_1)\right).
\end{align}
Here, $p_{\rm succ}$ represents the optimal discrimination probability. When two states are orthogonal to each other, we have $D(\rho_0,\rho_1) = 1$ and $p_{\rm succ} = 1$.

When the POVM is restricted to be realizable by an adaptive stabilizer operation, define
\begin{equation}\label{eq:SOdistance}
D_{\SO}(\rho_0,\rho_1) = \max_{\mathcal{A}\in\SO}\frac{1}{2} \sum_y\abs{\tr\left[E_y^{\mathcal{A}}(\rho_0-\rho_1)\right]},
\end{equation}
where $\{E_y^{\mathcal{A}}\}_y$ is a set of POVM realized by the stabilizer operation $\mathcal{A}$, and $y$ denotes the classical outcome. Due to the use of ancillary qubits, in general the number of outcomes $y$ is larger than the system dimension $2^n$. The corresponding optimal discrimination probability of two states under stabilizer operations is
\begin{equation}
p_{\rm succ}^{\SO}(\rho_0,\rho_1) = \frac{1}{2} \left(1+D_{\SO}(\rho_0,\rho_1)\right).
\end{equation}

Similarly, for non-adaptive stabilizer operations, define
\begin{equation}\label{eq:Cl-operational-distance}
D_{\Cl}(\rho_0,\rho_1) = \sup_{\substack{\mathcal{A}\in\SO\\\mathcal{A}\text{ non-adaptive}}}\frac{1}{2}\sum_y\abs{\tr\left[E_y^{\mathcal{A}}(\rho_0-\rho_1)\right]},
\end{equation}
where $\{E_y^{\mathcal{A}}\}_y$ is the POVM on the input realized by $\mathcal{A}$, including its ancillary preparations and classical postprocessing. The optimization allows any finite number of ancillary qubits. The corresponding optimal discrimination probability is
\begin{equation}
p_{\rm succ}^{\Cl}(\rho_0,\rho_1) = \frac{1}{2}\left(1+D_{\Cl}(\rho_0,\rho_1)\right).
\end{equation}
By definition of the three kinds of distinguishability, we have that
\begin{equation}
D(\rho_0,\rho_1)\geq D_{\SO}(\rho_0,\rho_1)\geq D_{\Cl}(\rho_0,\rho_1).
\end{equation}

To further study the distinguishability under adaptive or non-adaptive stabilizer operations, we show that in both cases ancillas are useless to achieve the optimal discrimination. For adaptive stabilizer operations, the optimum is attained by an $n$-qubit rank-one adaptive stabilizer basis. For the non-adaptive case, the optimum is attained by an $n$-qubit syndrome measurement. We first present the non-adaptive result. The key idea is that for a fixed pure stabilizer ancilla and fixed input-independent randomness, every non-adaptive Clifford measurement on the whole system induces a POVM that is a classical postprocessing of one syndrome measurement on the $n$-qubit input. Mixed stabilizer ancillas and classical randomness give convex combinations of these syndrome measurements, which cannot increase the optimal distinguishability. By convexity, there is one syndrome measurement achieving the highest distinguishability.

\begin{proposition}[Reduction of non-adaptive Clifford discrimination]\label{prop:nonadaptive-ancilla}
For every pair of $n$-qubit states $\rho_0$ and $\rho_1$,
\begin{equation}\label{eq:Cldistance}
D_{\Cl}(\rho_0,\rho_1) = \max_{C\in\Cl_n}\frac{1}{2}\sum_{y\in\{0,1\}^n}\abs{\tr\left[C\ketbra{y}C^{\dagger}(\rho_0-\rho_1)\right]}.
\end{equation}
Thus, a syndrome measurement $\{C\ketbra{y}C^{\dagger}:y\in\{0,1\}^n\}$ associated with a single Clifford gate $C$ attains the optimal distinguishability, without ancillary qubits or mid-circuit measurements. In particular, for every stabilizer state $\gamma$,
\begin{equation}\label{eq:Cl-ancilla-invariance}
D_{\Cl}(\rho_0\otimes\gamma,\rho_1\otimes\gamma) = D_{\Cl}(\rho_0,\rho_1).
\end{equation}
\end{proposition}

\begin{proof}[Proof of Proposition~\ref{prop:nonadaptive-ancilla}]
By convexity of the target $\sum_y\abs{\tr\left[E_y^{\mathcal{A}}(\rho_0-\rho_1)\right]}$, it suffices to consider a pure stabilizer ancillary state, which can be further set to the zero state by incorporating its preparation circuit into later gates. Furthermore, any mid-circuit measurement can be deferred to the end of the circuit. Thus, a non-adaptive Clifford measurement can always be realized by appending a $k$-qubit ancillary state $\ket{0^k}$, applying a Clifford unitary $U^{\dagger}$, and measuring all qubits in the computational basis, followed by classical postprocessing~\cite{aaronson2004improved}. Before classical postprocessing, the effective POVM on the $n$-qubit system has elements
\begin{equation}
E_y = (I\otimes\bra{0^k})U\ketbra{y}U^{\dagger}(I\otimes\ket{0^k}), \quad y\in\{0,1\}^{n+k},
\end{equation}
where $U\in\Cl_{n+k}$. Since classical postprocessing cannot increase distinguishability, it suffices to analyze this POVM.

We next expand the POVM element $E_y$ using a set of commuting Pauli operators. Let $g_j=UZ_jU^{\dagger}$ for $1\leq j\leq n+k$, and write $g^w=\prod_{j=1}^{n+k}g_j^{w_j}$ for $w\in \{0, 1\}^{n+k}$. Since $U$ is Clifford, the $g_j$ are commuting Pauli operators, and
\begin{equation}
U\ketbra{y}U^{\dagger} = 2^{-n-k}\sum_{w\in\{0,1\}^{n+k}}(-1)^{y\cdot w}g^w.
\end{equation}
Write $g^w=P_w\otimes Q_w$, where $P_w$ acts on the $n$-qubit input, $Q_w\in\{I,X,Y,Z\}^{\otimes k}$ acts on the ancillary system, and the overall sign is included in $P_w$. Since $\bra{0^k}Q_w\ket{0^k} = 1$ if $Q_w\in\{I,Z\}^{\otimes k}$ and $0$ otherwise, we have that
\begin{equation}\label{eq:Ey}
E_y = 2^{-n-k}\sum_{\substack{w\in\{0,1\}^{n+k}\\Q_w\in\{I,Z\}^{\otimes k}}}(-1)^{y\cdot w}P_w.
\end{equation}
Note that for two different labels $w$ and $v$ such that $Q_w, Q_v\in \{I,Z\}^{\otimes k}$, we have that $[Q_w, Q_v] = 0$. Since $[P_w\otimes Q_w, P_v\otimes Q_v] = 0$, this implies that $[P_w, P_v] = 0$. Thus, all Pauli operators in the sum within Eq.~\eqref{eq:Ey} commute. Collecting all these commuting Pauli operators, they must reside in an $n$-qubit stabilizer group. Thus, there exists an $n$-qubit Clifford gate $C$ with syndrome basis $\{C\ket{x}:x\in\{0,1\}^n\}$, such that $P_w$ is a linear combination of mutually orthogonal projectors $\{\Pi_x=C\ketbra{x}C^{\dagger}\}$. Thus, we can write
\begin{equation}
E_y = \sum_x T(y\mid x)\Pi_x.
\end{equation}
Due to the orthogonality, we have that $T(y\mid x) = \tr E_y \Pi_x$. Thus,
\begin{equation}\label{eq:feedback-fixed-postprocessing}
T(y\mid x)\geq0, \quad \sum_yT(y\mid x)=\tr\Pi_x=1.
\end{equation}
Then, for any two input states $\rho_0,\rho_1$,
\begin{equation}
\begin{aligned}
\frac{1}{2}\sum_y\abs{\tr[E_y(\rho_0-\rho_1)]}&\leq \frac{1}{2}\sum_{y,x}T(y\mid x)\abs{\tr[\Pi_x(\rho_0-\rho_1)]}\\
&= \frac{1}{2}\sum_x\abs{\tr[\Pi_x(\rho_0-\rho_1)]}\\
&\leq \max_{C\in\Cl_n}\frac{1}{2}\sum_x\abs{\tr[C\ketbra{x}C^{\dagger}(\rho_0-\rho_1)]}.
\end{aligned}
\end{equation}
This proves Eq.~\eqref{eq:Cldistance}. In particular, the above argument shows that any stabilizer ancillary state $\gamma$ can be ignored. Hence,
\begin{equation}\label{eq:feedback-fixed-free-ancilla}
D_{\Cl}(\rho_0\otimes\gamma,\rho_1\otimes\gamma) = D_{\Cl}(\rho_0,\rho_1).
\end{equation}
\end{proof}

We next show the adaptive counterpart. The underlying idea already appears in Theorem~4 and its proof in Ref.~\cite{Heimendahl2022SO}. Here we elaborate on it in a different way tailored to our goal. The key point is to analyze the structure of a stabilizer operation, which is always a convex combination of Clifford rotations of $n$-qubit measurements together with zero ancillary states. This is similar to the non-adaptive case, except that the $n$-qubit measurement may now be adaptive and need not be a syndrome measurement. We begin by recalling the original form of Theorem~4 as the following lemma.

\begin{lemma}[Kraus decomposition of $\SO$, Theorem~4 in Ref.~\cite{Heimendahl2022SO}]\label{lem:SOdecompose}
Any operation in $\SO_{n,m}$ is a convex combination of $\SO$ of the following type:
\begin{equation}
\mathcal{E}(\rho) = \tr_{m+1, \cdots, n+r}\left( \sum_i U_i (\Pi_i\rho \Pi_i \otimes \ketbra{0^r} ) U_i^{\dagger}\right),
\end{equation}
where $\{\Pi_i\}$ is an $n$-qubit projective measurement given by mutually orthogonal stabilizer code projectors and $U_i$ are Clifford unitaries acting on $n+r$ qubits.
\end{lemma}

Based on the above Lemma and its proof in Ref.~\cite{Heimendahl2022SO}, we can obtain that the maximal distinguishability of two states under Clifford adaptive circuits is obtained by the ancilla-free rank-one adaptive stabilizer basis, as shown in the following proposition.

\begin{proposition}[Reduction of adaptive Clifford discrimination]\label{prop:adaptive-ancilla-elimination}
For every pair of $n$-qubit states $\rho_0$ and $\rho_1$, we have that
\begin{equation}\label{eq:ancilla-free-characterization}
D_{\SO}(\rho_0,\rho_1) = \max_{\mathcal{A}\in \SO} \frac{1}{2} \sum_{i=1}^{2^n} \abs{\bra{\psi_i^{\mathcal{A}}}(\rho_0-\rho_1)\ket{\psi_i^{\mathcal{A}}}},
\end{equation}
where $\{\ket{\psi_i^{\mathcal{A}}}\}_{1\leq i\leq 2^n}$ is a rank-one stabilizer basis realized by a sequence of adaptive Pauli measurements.
\end{proposition}

\begin{proof}[Proof of Proposition~\ref{prop:adaptive-ancilla-elimination}]
We use the same reduction as in the proof of Theorem~4 of Ref.~\cite{Heimendahl2022SO}, which shows an adaptive stabilizer measurement can be represented as a tree whose branches correspond to sequences of Pauli-measurement outcomes. Meanwhile, the stabilizer operations can be viewed as a mixture of adaptive stabilizer measurements on the input system followed by a Clifford unitary on the system and the ancillary part.

Recall the stabilizer operation in Definition~\ref{def:SO}, we can always assume the ancillary state is $\ket{0^r}$ by separating its preparation Clifford circuit. We also put the step of discarding qubits at the end of the circuit, which has no influence on the measurement outcomes. Thus, the stabilizer operation can always be viewed as preparing a zero ancillary state, applying Clifford unitaries, and doing Pauli measurements. Since Clifford unitaries normalize the Pauli group, we can always put Clifford unitaries backward and implement an effective conjugated Pauli measurement first. As shown below, one can move $C$ through the Pauli measurement, replacing $P$ with $C^\dagger PC$ and combining the following Clifford gates into $C'C$. Here $C'$ may depend on the measurement outcome $b$.
\[
\vcenter{\hbox{%
\resizebox{0.95\linewidth}{!}{%
\begin{tikzpicture}[
    x=1cm,y=1cm,>=Latex,font=\small,
    panel/.style={draw=black!22,rounded corners=3pt,fill=white},
    measurement/.style={draw=black!65,rounded corners=2pt,
        fill=black!3,align=center,minimum height=0.80cm,inner sep=5pt},
    clifford/.style={draw=blue!60!black,fill=blue!4,
        minimum width=1.00cm,minimum height=0.80cm,inner sep=5pt},
    later/.style={draw=teal!70!black,fill=teal!6,
        minimum width=1.10cm,minimum height=0.80cm,inner sep=5pt},
    merged/.style={draw=teal!70!black,fill=teal!6,
        minimum width=1.80cm,minimum height=0.80cm,inner sep=5pt},
    quantum/.style={->,semithick,draw=black!75},
    classical/.style={->,semithick,draw=teal!70!black,
        double=white,double distance=0.9pt},
    port/.style={inner sep=2pt}
]
\begin{scope}[xshift=-4.70cm]
    \node[port] at (-3.55,-0.10) {$\rho$};
    \draw[quantum] (-3.25,-0.10) -- (3.55,-0.10);
    \node[clifford] (c) at (-2.35,-0.10) {$C$};
    \node[measurement,minimum width=2.10cm] (p) at (-0.15,-0.10)
        {measure $P$};
    \node[later] (d) at (2.20,-0.10) {$C'$};
    \draw[classical] (p.north) -- (-0.15,0.78);
    \node[port] at (-0.15,1.00) {$b$};
\end{scope}
\node[font=\LARGE] at (0,-0.10) {$\equiv$};
\begin{scope}[xshift=4.70cm]
    \node[port] at (-3.55,-0.10) {$\rho$};
    \draw[quantum] (-3.25,-0.10) -- (3.55,-0.10);
    \node[measurement,minimum width=2.65cm] (pc) at (-1.30,-0.10)
        {measure $C^\dagger PC$};
    \node[merged] (dc) at (2.00,-0.10) {$C'C$};
    \draw[classical] (pc.north) -- (-1.30,0.78);
    \node[port] at (-1.30,1.00) {$b$};
\end{scope}
\end{tikzpicture}
}
}}
\]

Thus, the stabilizer operation can always be realized by applying a sequence of Pauli measurements and then implementing a Clifford unitary. Following the proof of Ref.~\cite{Heimendahl2022SO}, each Pauli measurement can be classified into two cases depending on whether the Pauli measurement acts trivially on the ancillary system. Note that a Pauli operator can be written as $P_S\otimes P_A$. If $P_A\in \{I, Z\}^{r}$, then $P_A$ acts trivially on the ancilla $\ket{0^r}$ and the whole measurement reduces to a Pauli measurement $P_S$ on the input system, as shown below.
\[
\vcenter{\hbox{%
\resizebox{0.95\linewidth}{!}{%
\begin{tikzpicture}[
x=1cm,y=1cm,>=Latex,font=\small,
panel/.style={draw=black!22,rounded corners=3pt,fill=white},
measurement/.style={draw=black!65,rounded corners=2pt,
fill=black!3,align=center,minimum width=2.15cm,
minimum height=0.64cm,inner sep=5pt},
clifford/.style={draw=teal!70!black,fill=teal!6,
align=center,minimum width=4.30cm,
minimum height=1.50cm,inner sep=5pt},
coin/.style={draw=teal!70!black,rounded corners=2pt,
fill=teal!6,minimum height=0.50cm,inner sep=4pt},
output/.style={draw=blue!40!black,rounded corners=2pt,
fill=blue!2,inner sep=6pt},
quantum/.style={->,semithick,draw=black!75},
classical/.style={->,semithick,draw=teal!70!black,
double=white,double distance=0.9pt},
port/.style={inner sep=2pt},
initial/.style={anchor=east,inner sep=2pt},
jointbrace/.style={decorate,decoration={brace,amplitude=4pt},
thin,draw=black!65},
leader/.style={->,thin,draw=black!65}
]
\begin{scope}[xshift=-4.75cm]
\node[initial] at (-2.25, 0.00) {$\rho_S$};
\node[initial] at (-2.25,-0.80) {$\ketbra{0^r}_A$};
\draw[quantum] (-2.05, 0.00) -- (3.15, 0.00);
\draw[quantum] (-2.05,-0.80) -- (3.15,-0.80);
\node[measurement,minimum height=1.32cm] (jointa) at (0.10,-0.40)
{measure\\[2pt]$P_S\otimes P_A$};
\draw[classical] (jointa.north) -- (0.10,0.85) -- (3.15,0.85);
\node[port] at (3.45,0.85) {$b$};
\end{scope}
\node[font=\LARGE] at (0,-0.10) {$\equiv$};

\begin{scope}[xshift=4.75cm]
\node[initial] at (-2.25, 0.00) {$\rho_S$};
\node[initial] at (-2.25,-0.80) {$\ketbra{0^r}_A$};
\draw[quantum] (-2.05, 0.00) -- (3.15, 0.00);
\draw[quantum] (-2.05,-0.80) -- (3.15,-0.80);
\node[measurement] (systema) at (0.10,0.00) {measure $P_S$};
\draw[classical] (systema.north) -- (0.10,0.85) -- (3.15,0.85);
\node[port] at (3.45,0.85) {$b$};
\end{scope}
\end{tikzpicture}
}
}}
\]
Otherwise, the measurement acts nontrivially and can be replaced by input-independent classical randomness together with Clifford unitaries. The replacement gives the same outcome probabilities and conditional joint output states.
\[
\vcenter{\hbox{%
\resizebox{0.95\linewidth}{!}{%
\begin{tikzpicture}[
x=1cm,y=1cm,>=Latex,font=\small,
panel/.style={draw=black!22,rounded corners=3pt,fill=white},
measurement/.style={draw=black!65,rounded corners=2pt,
fill=black!3,align=center,minimum width=2.15cm,
minimum height=0.64cm,inner sep=5pt},
clifford/.style={draw=teal!70!black,fill=teal!6,
align=center,minimum width=4.30cm,
minimum height=1.50cm,inner sep=5pt},
coin/.style={draw=teal!70!black,rounded corners=2pt,
fill=teal!6,minimum height=0.50cm,inner sep=4pt},
output/.style={draw=blue!40!black,rounded corners=2pt,
fill=blue!2,inner sep=6pt},
quantum/.style={->,semithick,draw=black!75},
classical/.style={->,semithick,draw=teal!70!black,
double=white,double distance=0.9pt},
port/.style={inner sep=2pt},
initial/.style={anchor=east,inner sep=2pt},
jointbrace/.style={decorate,decoration={brace,amplitude=4pt},
thin,draw=black!65},
leader/.style={->,thin,draw=black!65}
]
\begin{scope}[xshift=-4.75cm,yshift=-4.12cm]
    \node[initial] at (-2.25, 0.00) {$\rho_S$};
    \node[initial] at (-2.25,-0.80) {$\ketbra{0^r}_A$};
    \draw[quantum] (-2.05, 0.00) -- (3.15, 0.00);
    \draw[quantum] (-2.05,-0.80) -- (3.15,-0.80);
    \node[measurement,minimum height=1.32cm] (jointb) at (0.10,-0.40)
        {measure\\[2pt]$P_S\otimes P_A$};
    \draw[classical] (jointb.north) -- (0.10,1.30) -- (3.15,1.30);
    \node[port] at (3.45,1.30) {$b$};
    \node[port] at (2.32,0.72) {$\Pr(0)=\Pr(1)=\tfrac12$};
    \draw[jointbrace] (3.28,0.08) -- (3.28,-0.88);
    \node[output] (outl) at (0,-1.95)
        {$U_b\bigl(\rho_S\otimes\ketbra{0^r}_A\bigr)U_b^\dagger$};
    \draw[leader] (3.45,-0.40) |- (outl.east);
\end{scope}
\node[font=\LARGE] at (0,-4.52) {$\equiv$};

\begin{scope}[xshift=4.75cm,yshift=-4.12cm]
    \node[initial] at (-2.25, 0.00) {$\rho_S$};
    \node[initial] at (-2.25,-0.80) {$\ketbra{0^r}_A$};
    \draw[quantum] (-2.05, 0.00) -- (3.15, 0.00);
    \draw[quantum] (-2.05,-0.80) -- (3.15,-0.80);
    \node[clifford] (ub) at (0.45,-0.40)
        {Clifford\\[3pt]{\footnotesize$\displaystyle
        U_b=\frac{I+(-1)^bP_S\otimes(P_AZ_q)}{\sqrt{2}}$}};
    \node[coin] (coinb) at (0.45,1.30) {fair bit $b$};
    \draw[classical] (coinb.east) -- (3.15,1.30);
    \draw[classical] (coinb.south) -- (ub.north);
    \node[port] at (3.45,1.30) {$b$};
    \node[port] at (2.32,0.72) {$\Pr(0)=\Pr(1)=\tfrac12$};
    \draw[jointbrace] (3.28,0.08) -- (3.28,-0.88);
    \node[output] (outr) at (0,-1.95)
        {$U_b\bigl(\rho_S\otimes\ketbra{0^r}_A\bigr)U_b^\dagger$};
    \draw[leader] (3.45,-0.40) |- (outr.east);
\end{scope}
\end{tikzpicture}
}
}}
\]
Here, $Z_q$ is a single-qubit Pauli $Z$ operator acting on the ancillary system, which always exists due to $P_A\notin\{I,Z\}^{\otimes r}$. One can verify that $U_b^{\dagger}U_b = I$ and $U_b$ normalizes the Pauli group, so that $U_b$ is a valid Clifford unitary.

Combining the reduction above, one only needs to consider the Pauli measurements on the input system and put the Clifford unitary at the end of the circuit. The other parts are replaced by input-independent classical randomness. Next, we show that the final Pauli measurements commute with each other. Assuming that until the $i$-th round, we have done commuting Pauli measurements $\{P^{(1)}, P^{(2)}_{i_1}, \cdots, P^{(j)}_{i_1\cdots i_{j-1}}\}$ and obtaining measurement outcomes $i_1\cdots i_j$. Here, $P^{(j)}$ is the $j$-th Pauli measurement operator depending on the previous outcome $i_1\cdots i_{j-1}$ and $\{P^{(1)}, P^{(2)}_{i_1}, \cdots, P^{(j)}_{i_1\cdots i_{j-1}}\}$ commutes with each other. Now we consider the next measurement in the branch $i_1\cdots i_j$. If one chooses a Pauli measurement that does not commute with a previous measurement in $\{P^{(1)}, P^{(2)}_{i_1}, \cdots, P^{(i)}_{i_1\cdots i_{j-1}}\}$, it was proved in Ref.~\cite{Heimendahl2022SO} that this measurement can be replaced by a Clifford operation conditioning on an input-independent random variable and does not contribute to the measurement outcomes and the generation of a new branch. Only the commuting Pauli measurements acting on the input system can output measurement outcomes depending on the input state. For instance, assuming the current state is $\ket{\psi}=\alpha\ket{000}+\beta\ket{111}$, with $|\alpha|^2+|\beta|^2=1$, satisfies $P^{(1)}\ket{\psi}=P^{(2)}_0\ket{\psi}=\ket{\psi}$, where $P^{(1)}=Z_1Z_2$ and $P^{(2)}_0=Z_1Z_3$ are the previously measured Pauli observables. The recorded outcomes are $i_1=i_2=0$. If the next measurement observable is $X_1X_2X_3$, which commutes with both preceding observables, then the whole measurement set becomes $\{Z_1Z_2, Z_1Z_3, X_1X_2X_3\}$. The procedure is shown below.
\[
\vcenter{\hbox{%
\resizebox{0.48\linewidth}{!}{%
\begin{tikzpicture}[
    x=1cm,y=1cm,>=Latex,font=\small,
    panel/.style={draw=black!22,rounded corners=3pt,fill=white},
    measure/.style={draw=black!60,rounded corners=2pt,fill=black!3,
        minimum height=0.62cm,inner sep=6pt},
    state/.style={draw=black!40,rounded corners=2pt,fill=white,
        minimum height=0.62cm,inner sep=6pt},
    coin/.style={draw=teal!70!black,rounded corners=2pt,fill=teal!7,
        minimum height=0.62cm,inner sep=6pt},
    gate/.style={draw=teal!70!black,fill=teal!7,
        minimum width=0.80cm,minimum height=0.52cm,inner sep=4pt},
    leaf0/.style={draw=blue!55!black,rounded corners=2pt,fill=blue!3,
        minimum height=0.64cm,inner sep=5pt},
    leaf1/.style={draw=violet!60!black,rounded corners=2pt,fill=violet!3,
        minimum height=0.64cm,inner sep=5pt},
    lab/.style={fill=white,inner sep=2pt,align=center},
    flow/.style={->,semithick,draw=black!70}
]
\node[state] (ina) at (0,0)
    {$\ket{\psi}=\alpha\ket{000}+\beta\ket{111}$};
\node[measure] (xxx) at (0,-0.95) {measure $X_1X_2X_3$};
\draw[flow] (ina) -- (xxx);
\node[leaf0] (a0) at (-3.15,-3.10)
    {$\displaystyle\frac{\ket{000}+\ket{111}}{\sqrt2}$};
\node[leaf1] (a1) at (3.15,-3.10)
    {$\displaystyle\frac{\ket{000}-\ket{111}}{\sqrt2}$};
\draw[flow] (xxx) -- node[lab,left]
    {$i_3=0$\\$\Pr=\tfrac12|\alpha+\beta|^2$} (a0);
\draw[flow] (xxx) -- node[lab,right]
    {$i_3=1$\\$\Pr=\tfrac12|\alpha-\beta|^2$} (a1);
\end{tikzpicture}
}
}}
\]
If the next measurement observable is $Z_1X_3$, which commutes with $Z_1Z_2$ but anticommutes with $Z_1Z_3$, then the procedure can then be replaced by sampling a fair bit $i_3$ and applying a Clifford unitary according to $i_3$. The measurement outcome distribution of $i_3$ and the conditional resulting state remain unchanged after replacement. The whole measurement set remains $\{Z_1Z_2, Z_1Z_3\}$ shown below.
\[
\vcenter{\hbox{%
\resizebox{0.95\linewidth}{!}{%
\begin{tikzpicture}[
    x=1cm,y=1cm,>=Latex,font=\small,
    panel/.style={draw=black!22,rounded corners=3pt,fill=white},
    measure/.style={draw=black!60,rounded corners=2pt,fill=black!3,
        minimum height=0.62cm,inner sep=6pt},
    state/.style={draw=black!40,rounded corners=2pt,fill=white,
        minimum height=0.62cm,inner sep=6pt},
    coin/.style={draw=teal!70!black,rounded corners=2pt,fill=teal!7,
        minimum height=0.62cm,inner sep=6pt},
    gate/.style={draw=teal!70!black,fill=teal!7,
        minimum width=0.80cm,minimum height=0.52cm,inner sep=4pt},
    leaf0/.style={draw=blue!55!black,rounded corners=2pt,fill=blue!3,
        minimum height=0.64cm,inner sep=5pt},
    leaf1/.style={draw=violet!60!black,rounded corners=2pt,fill=violet!3,
        minimum height=0.64cm,inner sep=5pt},
    lab/.style={fill=white,inner sep=2pt,align=center},
    flow/.style={->,semithick,draw=black!70}
]
\node[state] (inb0) at (-4.80,-5.20) {$\ket{\psi}=\alpha\ket{000}+\beta\ket{111}$};
\node[state] (inb1) at ( 4.80,-5.20) {$\ket{\psi}=\alpha\ket{000}+\beta\ket{111}$};
\node[measure] (zx) at (-4.80,-6.15) {measure $Z_1X_3$};
\node[coin] (coin) at (4.80,-6.15) {fair bit $i_3$};
\draw[flow] (inb0) -- (zx);
\draw[flow] (inb1) -- (coin);
\node[gate] (z0) at (2.80,-8.05) {$Z_3$};
\node[gate] (h0) at (2.80,-8.90) {$H_3$};
\node[gate] (h1) at (6.80,-8.05) {$H_3$};
\node[gate] (z1) at (6.80,-8.90) {$Z_3$};
\draw[flow] (coin) -- node[lab,left]
    {$i_3=0$\\$\Pr=\tfrac12$} (z0);
\draw[flow] (coin) -- node[lab,right]
    {$i_3=1$\\$\Pr=\tfrac12$} (h1);
\draw[flow] (z0) -- (h0);
\draw[flow] (h1) -- (z1);
\node[leaf0] (l0) at (-6.80,-10.05)
    {$\alpha\ket{00+}-\beta\ket{11-}$};
\node[leaf1] (l1) at (-2.80,-10.05)
    {$\alpha\ket{00-}+\beta\ket{11+}$};
\node[leaf0] (r0) at (2.80,-10.05)
    {$\alpha\ket{00+}-\beta\ket{11-}$};
\node[leaf1] (r1) at (6.80,-10.05)
    {$\alpha\ket{00-}+\beta\ket{11+}$};
\draw[flow] (zx) -- node[lab,left,pos=0.44]
    {$i_3=0$\\$\Pr=\tfrac12$} (l0);
\draw[flow] (zx) -- node[lab,right,pos=0.44]
    {$i_3=1$\\$\Pr=\tfrac12$} (l1);
\draw[flow] (h0) -- (r0);
\draw[flow] (z1) -- (r1);
\node[font=\LARGE] at (0,-7.85) {$\equiv$};
\end{tikzpicture}
}
}}
\]
Iterating the above reductions expresses any stabilizer operation $\mathcal{E}$ in $\SO_{n,m}$ with the following form
\begin{equation}
\mathcal{E} = \sum_{\lambda} q_{\lambda}\mathcal{E}_{\lambda},
\end{equation}
where
\begin{equation}
\mathcal{E}_{\lambda}(\rho) = \tr_{m+1, \cdots, n+r_{\lambda}}\left( \sum_{i_{\lambda}} U_{i_{\lambda}} (\Pi_{\lambda, i_{\lambda}}\rho \Pi_{\lambda, i_{\lambda}} \otimes \ketbra{0^{r_{\lambda}}}) U_{i_{\lambda}}^{\dagger}\right).
\end{equation}
The above form of the channel $\mathcal{E}$ means implementing the channel $\mathcal{E}_{\lambda}$ with probability $q_\lambda$ after fixing the random variable value $\lambda$. This $\lambda$ originates from the input-independent random variable in the reduction. The key point is that for every $\lambda$, we have the mutually orthogonal stabilizer code projectors acting only on the input system:
\begin{equation}\label{eq:normal-form-projectors}
\{\Pi_{\lambda, i_{\lambda}}\}_{i_{\lambda}},
\qquad
\Pi_{\lambda, i_{\lambda}}\Pi_{\lambda, j_{\lambda}}
=\delta_{ij}\Pi_{\lambda, i_{\lambda}},
\qquad
\sum_{i_{\lambda}} \Pi_{\lambda, i_{\lambda}} = I.
\end{equation}
Note that $\{\Pi_{\lambda, i_{\lambda}}\}_{i_{\lambda}}$ is realized by a sequence of Pauli measurements. The corresponding measurement outcomes are $\{i_{\lambda}\}$ where the probability of obtaining $i_{\lambda}$ is $\tr(\Pi_{\lambda, i_{\lambda}}\rho)$. For a binary discrimination protocol, given an input state $\rho$, a discrimination experiment will output label $y\in \{0, 1\}$ with probability
\begin{equation}\label{eq:SO-measurement-normal-form}
p(y|\rho) = \sum_{\lambda, i_{\lambda}} q_{\lambda} T(y|\lambda, i_{\lambda})\tr(\Pi_{\lambda, i_{\lambda}}\rho).
\end{equation}
Here, $T(y|\lambda, i_{\lambda})$ is the probability of outputting label $y$ given $\lambda$ and measurement outcome $i_{\lambda}$. Clearly, we have that $\sum_y T(y|\lambda, i_{\lambda}) = 1$. Using the total variation distance, the distinguishability of two states $\rho_0$ and $\rho_1$ is upper bounded as follows.
\begin{equation}
\begin{split}
D_{\SO}(\rho_0,\rho_1) &= \frac{1}{2} \sum_y \abs{p(y_0|\rho) - p(y_1|\rho)}\\
&\leq \frac{1}{2} \sum_y \sum_{\lambda, i_{\lambda}} q_{\lambda} T(y|\lambda, i_{\lambda}) \abs{\tr(\Pi_{\lambda, i_{\lambda}}(\rho_0 - \rho_1))}\\
&\leq \max_{\lambda }\frac{1}{2} \sum_{i_{\lambda}}\abs{\tr(\Pi_{\lambda, i_{\lambda}}(\rho_0 - \rho_1))}.
\end{split}
\end{equation}
Note that $\sum_{i_{\lambda}} \Pi_{\lambda, i_{\lambda}} = I$, and each projector $\Pi_{\lambda, i_{\lambda}}$ corresponds to a set of commuting Pauli operators $\{P^{(1)}, P^{(2)}_{i_1}, \cdots, P^{(j)}_{i_1\cdots i_{j-1}}\cdots\}$. If there is a projector $\Pi_{\lambda, i_{\lambda}}$ whose rank $r(\Pi_{\lambda, i_{\lambda}}) = \tr(\Pi_{\lambda, i_{\lambda}})$ is larger than 1, this means $\abs{\{P^{(1)}, P^{(2)}_{i_1}, \cdots, P^{(j)}_{i_1\cdots i_{j-1}}\cdots\}} < n$. We can add new independent and commuting Pauli operators to this set to make its size $n$. Through this step, we can further decompose $\Pi_{\lambda, i_{\lambda}}$ as
\begin{equation}
\Pi_{\lambda, i_{\lambda}} = \sum_{l_i = 1}^{r(\Pi_{\lambda, i_{\lambda}})} \ketbra{\psi_{l_i}}.
\end{equation}
Here, $\{ \ketbra{\psi_{l_i}}, 1\leq l_i\leq r(\Pi_{\lambda, i_{\lambda}}), i_{\lambda}\}$ forms a rank-one stabilizer basis realized by a sequence of adaptive Pauli measurements. Its size is $2^n$. Then, we have
\begin{equation}
\begin{split}
D_{\SO}(\rho_0,\rho_1) &\leq \max_{\lambda}\frac{1}{2} \sum_{i_{\lambda}}\sum_{l_i}\abs{\tr(\ketbra{\psi_{l_i}}(\rho_0 - \rho_1))}\\
&= \max_{\mathcal{A}\in \SO} \frac{1}{2} \sum_{i=1}^{2^n} \abs{\bra{\psi_i^{\mathcal{A}}}(\rho_0-\rho_1)\ket{\psi_i^{\mathcal{A}}}}.
\end{split}
\end{equation}
\end{proof}

\begin{figure}[t]
\centering
\includegraphics[width=0.95\linewidth]{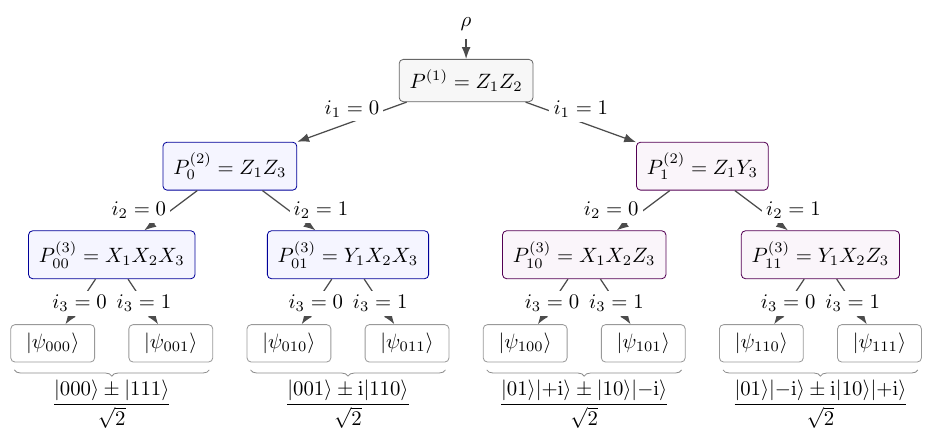}
\caption{Tree representation of a $3$-qubit adaptive stabilizer measurement. The states $\ket{\pm \mathrm{i}} = (\ket{0}\pm \mathrm{i}\ket{1})/\sqrt{2}$. The leaf node is a projector $\Pi_{i} = \ketbra{\psi_{i}} =\frac{I+(-1)^{i_1}Z_1Z_2}{2}\frac{I+(-1)^{i_2}P^{(2)}_{i_1}}{2}\frac{I+(-1)^{i_3}P^{(3)}_{i_1i_2}}{2}$ for $i=i_1i_2i_3$. The measurement probability distribution is $p(i)=\tr(\Pi_{i}\rho)=\bra{\psi_i}\rho\ket{\psi_i}$.}
\label{fig:adaptive-stabilizer-tree}
\end{figure}

At the end of this section, we illustrate a $3$-qubit example of adaptive stabilizer measurement in Fig.~\ref{fig:adaptive-stabilizer-tree}. Each rank-one projector corresponds to a set of commuting Pauli operators, but different projectors may correspond to different Pauli operators.

\section{Exponential separations among three measurement classes}
\subsection{Separation between non-adaptive and adaptive stabilizer operations}\label{sec:feedback-construction}
We start by showing an exponential separation between non-adaptive and adaptive stabilizer operations in distinguishing two stabilizer states. Particularly, we construct a one-bit data hiding protocol in which the adaptive Clifford strategy has perfect discrimination, but the non-adaptive strategy has exponentially small distinguishability. The key observation is that the adaptive strategy can choose different and even incompatible Pauli measurements according to a classical flag, while the non-adaptive strategy must fix the basis for measurements. To encode a classical message $b\in \{0, 1\}$, we define the encoding state as
\begin{equation}\label{eq:feedback-flagged-states}
\sigma_b^{(m)} = \frac{1}{3^m}\sum_{s\in\{X,Y,Z\}^m}\ketbra{s}_F\otimes\frac{I+(-1)^bP_s}{2^m}.
\end{equation}
Here, $\ket{s} = \ket{s_1\cdots s_m}$ is a $2m$-qubit computational-basis state labeling the Pauli basis. Each $s_j$ is recorded in two qubits, and we define $P_{s_j}$ as Pauli $X$, $Y$, and $Z$ when $s_j$ is $10$, $11$, and $01$, respectively. The Pauli operator is then defined as $P_s = \bigotimes_{j=1}^m P_{s_j}$. For each $s$, $\frac{I+(-1)^bP_s}{2^m}$ is a stabilizer projector onto the eigenspace of $P_s$ with eigenvalue $(-1)^b$. Thus, $\sigma_b^{(m)}$ is a $3m$-qubit mixed stabilizer state.

We next determine the distinguishability of $\sigma_0^{(m)}$ and $\sigma_1^{(m)}$ under two kinds of Clifford measurements. After receiving the state, an adaptive strategy can start by measuring the first $2m$ qubits in the computational basis and obtain the value of $s$. Then, the receiver measures the last $m$ qubits in the Pauli operator basis $P_s$ to obtain $b$. Note that this step can be realized by measuring the $j$-th qubit with the single-qubit Pauli operator $P_{s_j}$, and the parity of these $m$ qubit-measurement outcomes equals $b$. This adaptive strategy recovers the hiding bit $b$ perfectly using one round of classical feed-forward. Consequently, $D_{\SO}\big(\sigma_0^{(m)},\sigma_1^{(m)}\big) = 1$.

In contrast, any fixed stabilizer measurement is no more informative than measuring all the classical labels on the first $2m$ qubits and the last $m$ qubits with a fixed commuting Pauli group. An $m$-qubit commuting Pauli group contains at most $\Theta(2^m)$ full-weight Paulis, where there are $3^m$ different $P_s$. This makes $D_{\Cl}\big(\sigma_0^{(m)},\sigma_1^{(m)}\big)$ scale as $O(2/3)^m$. More precisely, we have the following theorem

\begin{theorem}[Exponential separation between non-adaptive and adaptive stabilizer operations]\label{thm:nonadptive}
For any $m$-qubit system, set $\sigma_b^{(m)}$ according to Eq.~\eqref{eq:feedback-flagged-states}, we have that
\begin{align}
\label{eq:flagadaptive}&D_{\SO}\big(\sigma_0^{(m)},\sigma_1^{(m)}\big) = 1;\\
\label{eq:flagnonadaptive}&D_{\Cl}\big(\sigma_0^{(m)},\sigma_1^{(m)}\big) = \frac{2^{m-1} + (m - 1)\bmod 2}{3^m}.
\end{align}
\end{theorem}

\begin{proof}[Proof of Theorem~\ref{thm:nonadptive}]
Eq.~\eqref{eq:flagadaptive} has been clarified. Here, we prove Eq.~\eqref{eq:flagnonadaptive}, where the proof idea is also applicable to Theorem~\ref{thm:feedback-separation}. Let $F$ be the $2m$-qubit system containing the classical label $s$, and $A$ the $m$-qubit system on which $P_s$ acts. By Eq.~\eqref{eq:feedback-flagged-states},
\begin{equation}
\sigma_0^{(m)}-\sigma_1^{(m)} = \frac{2}{3^m2^m}\sum_{s\in\{X,Y,Z\}^m}\ketbra{s}_F\otimes P_s.
\end{equation}
Proposition~\ref{prop:nonadaptive-ancilla} therefore gives
\begin{equation}\label{eq:feedback-sigma-joint-distance}
D_{\Cl}\big(\sigma_0^{(m)},\sigma_1^{(m)}\big) = \frac{1}{3^m2^m}\max_{C\in\Cl_{3m}}\sum_y\abs{\sum_s\tr\left[C\ketbra{y}C^{\dagger}(\ketbra{s}_F\otimes P_s)\right]}.
\end{equation}

Similar to the proof of Proposition~\ref{prop:nonadaptive-ancilla}, we expand $C\ketbra{y}C^{\dagger}$ with stabilizer generators. Let $g_j = C Z_j C^{\dagger}$ for $1\leq j\leq 3m$, and write $g^w=\prod_{j=1}^{3m}g_j^{w_j}$ for $w\in \{0, 1\}^{3m}$. Then,
\begin{equation}
C\ketbra{y}C^{\dagger} = 2^{-3m}\sum_{w\in\{0,1\}^{3m}}(-1)^{y\cdot w}g^w.
\end{equation}
Write $g^w=Q_w\otimes P_w$, where $Q_w\in\{I,X,Y,Z\}^{\otimes 2m}$ acts on $F$, $P_w$ acts on $A$, and the overall sign is included in $P_w$. Since $\bra{s}Q_w\ket{s}=0$ whenever $Q_w$ contains $X$ or $Y$, we have that
\begin{equation}
\begin{split}
E_{y|s} \coloneqq& \bra{s}_F C\ketbra{y}C^{\dagger}\ket{s}_F\\
=& 2^{-3m}\sum_{\substack{w\in\{0,1\}^{3m}\\Q_w\in\{I,Z\}^{\otimes2m}}}(-1)^{y\cdot w}\bra{s}Q_w\ket{s}P_w.
\end{split}
\end{equation}
Correspondingly, our target is
\begin{equation}
\tr\left[C\ketbra{y}C^{\dagger}(\ketbra{s}_F\otimes P_s)\right] = \tr\big[ E_{y|s}P_s\big].
\end{equation}
Note that for different $E_{y|s}$, the Pauli terms $P_w$ in the summation are the same since the condition $Q_w\in\{I,Z\}^{\otimes2m}$ is independent of $y$ and $s$. Meanwhile, for any two remaining terms, we have that $[Q_w, Q_v]=0$ and $[Q_w\otimes P_w, Q_v\otimes P_v]=0$, which implies $[P_w, P_v]=0$. All remaining Pauli terms $P_w$ are a linear combination of a common stabilizer bases $\{\Pi_x=C_A\ketbra{x}C_A^{\dagger}\}$, where $C_A\in\Cl_m$.

As in the proof of Proposition~\ref{prop:nonadaptive-ancilla}, write $T(y\mid s,x)=\tr(E_{y|s}\Pi_x)$, and we have
\begin{equation}
E_{y|s} = \sum_x T(y\mid s,x)\Pi_x, \quad T(y\mid s,x)\geq 0, \quad \sum_y T(y\mid s,x) = 1.
\end{equation}
Thus,
\begin{equation}
\begin{split}
D_{\Cl}\big(\sigma_0^{(m)},\sigma_1^{(m)}\big) &= \frac{1}{3^m2^m}\max_{C\in\Cl_{3m}}\sum_y\abs{\sum_s\tr E_{y|s}P_s}\\
&\leq \frac{1}{3^m2^m}\max_{C\in\Cl_{3m}}\sum_{y,x,s} T(y\mid s,x)\abs{\tr \Pi_x P_s}\\
&= \frac{1}{3^m2^m}\max_{C\in\Cl_{3m}}\sum_{x,s} \abs{\tr \Pi_x P_s}\\
&= \frac{1}{3^m2^m}\max_{C_A\in\Cl_{m}}\sum_{x,s} \abs{\tr \Pi_x P_s}.
\end{split}
\end{equation}
Note that measuring $F$ in the computational basis and $A$ in the $\{\Pi_x\}$ basis achieves the distinguishability in the last line.
\begin{equation}
\begin{split}
D_{\Cl}\big(\sigma_0^{(m)},\sigma_1^{(m)}\big) &\geq \frac{1}{3^m2^m}\sum_{s,x}\abs{\sum_{s'}\tr\left[\ketbra{s}\otimes \Pi_x(\ketbra{s'}_F\otimes P_s)\right]}\\
&=\frac{1}{3^m2^m}\sum_{x,s} \abs{\tr \Pi_x P_s}.
\end{split}
\end{equation}
Thus,
\begin{equation}
D_{\Cl}\big(\sigma_0^{(m)},\sigma_1^{(m)}\big) = \frac{1}{3^m2^m}\max_{C_A\in\Cl_{m}}\sum_{x,s} \abs{\tr \Pi_x P_s}, \quad P_s \in \{X, Y, Z\}^{\otimes n}.
\end{equation}
To evaluate the above term, we further expand $\Pi_x$ using Pauli operators. Suppose $h_j = C_A Z_j C_A^{\dagger}$, $h^w = \prod_{j=1}^m h_j^{w_j}$ for $w\in \{0, 1\}^m$, and $\mathcal{S} = \langle h_1, h_2, \cdots, h_m\rangle$ then
\begin{align}
\Pi_x &= 2^{-m}\sum_{w\in \{0, 1\}^m} (-1)^{x\cdot w}h^w,\\
\tr \Pi_x P_s &= 2^{-m}\sum_{w\in \{0, 1\}^m} (-1)^{x\cdot w} \tr h^w P_s.
\end{align}
Clearly, only when $h^w$ is a full-weight Pauli operator (up to a phase), $\abs{\tr \Pi_x P_s} = 1$ hold for every $x$. Otherwise, $\abs{\tr \Pi_x P_s} = 0$ for every $x$. Thus,
\begin{equation}
D_{\Cl}\big(\sigma_0^{(m)},\sigma_1^{(m)}\big) = \frac{1}{3^m}\max_{\mathcal{S}} \abs{\{h\in \mathcal{S}, [h]\in \{[X], [Y], [Z]\}^{\otimes m}\}}.
\end{equation}
An $m$-qubit stabilizer group has at most $2^{m-1}$ or $2^{m-1}+1$ full-weight Pauli operators when $m$ is odd~\cite{Tran2015entanglement} or even~\cite{Eltschka2020maximumnbody}, respectively. We have that
\begin{equation}
D_{\Cl}\big(\sigma_0^{(m)},\sigma_1^{(m)}\big) = \frac{2^{m-1} + (m - 1)\bmod 2}{3^m},
\end{equation}
which proves Eq.~\eqref{eq:flagnonadaptive}.
\end{proof}

\subsection{Separation between adaptive stabilizer and generic operations with mixed stabilizer state encoding}\label{sc:hstatehiding}
We now introduce a data hiding protocol against Clifford adaptive circuits, which separates the distinguishability between adaptive stabilizer and generic operations. Although we motivate the construction using single-qubit magic states, the resulting encoding states are in fact mixed stabilizer states. To hide the data against any Clifford attack, a natural requirement for the encoding states is that they have little overlap with any pure stabilizer states. In the single-qubit case, the best candidate is $T_{\pm}$ state. Particularly, we define the single-qubit Hermitian unitary $h$ as
\begin{equation}\label{eq:hdef}
h = \frac{X+Y+Z}{\sqrt{3}},
\end{equation}
where $h^2 = I$. The two orthogonal $T_{\pm}$ states are defined as\footnote{Note that this definition uses the convention of Ref.~\cite{Bravyi2005Clifford} and is different from the ``other" $T$-state: $\ket{T} = \frac{1}{\sqrt{2}}(\ket{0}+e^{i\pi/4}\ket{1})$.}
\begin{equation}
\ketbra{T_{\pm}} = \frac{I \pm h}{2} = \frac{1}{2} \left( I \pm \frac{1}{\sqrt{3}}(X+Y+Z) \right).
\end{equation}
It has been shown in ~\cite[Lemma~1 and Corollary~1]{stratton2026quantumstatediscriminationstabilizer} that the distinguishability of two states $\ketbra{T_{\pm}}$ is strictly less than $1/\sqrt{3}$ under Clifford adaptive circuits with one ancillary qubit. This makes these two states good candidates for hiding data against Clifford adaptive circuits.

To boost this indistinguishability, we consider the $n$-qubit even/odd mixtures~\cite{DiVincenzo2002hiding} and define
\begin{align}
\label{eq:nT0state}\rho_0^{(n)}&=2^{-n+1}\sum_{I\subset[n],\ \text{$|I|$ even}}\ketbra{T_+}^{\otimes I}\otimes\ketbra{T_-}^{\otimes I^{c}}, \\
\label{eq:nT1state}\rho_1^{(n)}&=2^{-n+1}\sum_{I\subset[n],\ \text{$|I|$ odd}}\ketbra{T_+}^{\otimes I}\otimes\ketbra{T_-}^{\otimes I^{c}}.
\end{align}
By direct calculation, one can find that
\begin{equation}\label{eq:mainstates}
\rho_b^{(n)} = 2^{-n} \left[ I+(-1)^b h^{\otimes n} \right], \quad b\in\{0,1\}.
\end{equation}
Because $h^{\otimes n}$ is a Hermitian involution, it follows that $\rho_0^{(n)}\rho_1^{(n)} = 2^{-2n}(I+h^{\otimes n})(I-h^{\otimes n}) = 0$. The two states have orthogonal support. Consequently, an unrestricted POVM (performing the Helstrom measurement) can perfectly distinguish the hidden bit $b$ with a single shot.

Remarkably, although $\rho_b^{(n)}$ is introduced via $T_\pm$ magic states, it is in fact a \emph{mixed stabilizer state} whenever $n$ is even. Consistent with Ref.~\cite{Heinrich2019robustnessofmagic}, the two-qubit states $\omega_b \coloneqq \rho_b^{(2)} = \frac{1}{4}(II + (-1)^b h^{\otimes 2})$ lie in the stabilizer polytope. Explicitly, they admit the uniform decompositions
\begin{align}
\omega_0 &= \frac{1}{12}\Bigl[(II+XY)(II+YX) + (II+YZ)(II+ZY) + (II+ZX)(II+XZ)\Bigr], \label{eq:omega0-decomp}\\
\omega_1 &= \frac{1}{12}\Bigl[(II-XX)(II-ZZ) + (II-XY)(II-YZ) + (II-YX)(II-ZY)\Bigr], \label{eq:omega1-decomp}
\end{align}
where each factor $\frac{1}{4}(II\pm P)(II\pm Q)$ is a pure two-qubit stabilizer state, as each paired Pauli $P$ and $Q$ commute. Grouping the $n$ qubits into $n/2$ pairs then gives the mixed stabilizer representation
\begin{equation}\label{eq:nwstates}
\rho_b^{(n)} = 2^{-n/2+1}\sum_{\substack{x\in\F_2^{n/2}\\ x_1+\cdots+x_{n/2}=b}} \bigotimes_{j=1}^{n/2} \omega_{x_j}.
\end{equation}
For odd $n$, appending an ancillary qubit in $\ketbra{0}$ yields the orthogonal mixed stabilizer states $\widetilde{\rho}_b^{(n)} = \rho_b^{(n-1)}\otimes\ketbra{0}$, which have the same distinguishability as $\rho_b^{(n-1)}$ under stabilizer operations.

Let us now consider the distinguishability under Clifford operations. Notice that the difference of two states $\big\{\rho_0^{(n)}, \rho_1^{(n)}\big\}$ is proportional to $h^{\otimes n}$, which covers all $3^n$ full-weight Pauli operators. The size of $3^n$ indicates that the appearing Pauli operators cannot be simply covered by a polynomial number of stabilizer groups. From this intuition, one can show that the distance between $\rho_0^{(n)}$ and $\rho_1^{(n)}$ is at most $(2/3)^{n/2}$ under non-adaptive Clifford measurements. Meanwhile, the same scaling is also achievable by choosing stabilizer measurements with all stabilizer group generators as full-weight Pauli operators. An example of the stabilizer groups is $\langle \{ Y_j\prod_{1\leq i\leq n, i\neq j} X_i,  1\leq j\leq n\} \rangle$. We present the result and the proof below.

\begin{proposition}\label{prop:nonadaptive}
For any $n$-qubit system, set $\rho_b^{(n)} = 2^{-n} [I+(-1)^b h^{\otimes n} ]$, $b\in \{0, 1\}$, $h = (X+Y+Z)/\sqrt{3}$. Now consider the distinguishability under non-adaptive Clifford operations. For odd $n$ we have that
\begin{equation}\label{eq:oddnonadaptivebound}
D_{\Cl} \big(\rho_0^{(n)},\rho_1^{(n)}\big) = \frac{1}{\sqrt{2}}\left(\frac{2}{3}\right)^{n/2},
\end{equation}
while for even $n$ we have that
\begin{equation}
\frac{2^{n/2}+1}{2\cdot 3^{n/2}} \leq D_{\Cl} (\rho_0^{(n)},\rho_1^{(n)}) \leq \sqrt{\frac{2^{n-1}+1}{3^n}}.
\end{equation}
In both cases, $D_{\Cl} (\rho_0^{(n)},\rho_1^{(n)}) = \Theta\left(\left(\frac{2}{3}\right)^{n/2}\right)$.
\end{proposition}
\begin{proof}[Proof of Proposition~\ref{prop:nonadaptive}]
Recall that $\rho_b^{(n)} = 2^{-n} \left[ I+(-1)^b h^{\otimes n} \right]$, $b\in\{0,1\}$, $\rho_0^{(n)} - \rho_1^{(n)} = 2^{1-n} h^{\otimes n}$, and $h = \frac{1}{\sqrt{3}}(X+Y+Z)$. Under non-adaptive Clifford measurements, the distinguishability of two states is
\begin{equation}
\begin{split}
D_{\Cl}\big(\rho_0^{(n)}, \rho_1^{(n)}\big) &= \max_C \frac{1}{2}\sum_{x \in \{0,1\}^n} \abs{\tr\left( C\ketbra{x}C^\dagger (\rho_0^{(n)} - \rho_1^{(n)}) \right)}\\
&= 2^{-n}\max_C \sum_{x \in \{0,1\}^n} \abs{\tr\left( C\ketbra{x}C^\dagger h^{\otimes n} \right)}.
\end{split}
\end{equation}
The Clifford measurement $C\ketbra{x}C^\dagger$ corresponds to a stabilizer group or a syndrome measurement, which we denote as $G = \langle g_1, g_2, \cdots, g_n\rangle$. Here $g_i$ is the stabilizer generator. Then
\begin{equation}
C\ketbra{x}C^\dagger = 2^{-n}\sum_{w}(-1)^{x\cdot w}g^w,
\end{equation}
where $w = (w_1\cdots w_n)\in \F_2^n$, and $g^w = \prod_{i=1}^n g_i^{w_i}$. Thus,
\begin{equation}
\begin{split}
D_{\Cl}\big(\rho_0^{(n)}, \rho_1^{(n)}\big) = 2^{-n}\max_{\{g_i\}} \sum_{x \in \{0,1\}^n} \abs{\tr\left( 2^{-n}\sum_{w}(-1)^{x\cdot w}g^w h^{\otimes n} \right)}.
\end{split}
\end{equation}
To make the inner product nonzero, we need $g^w$ and $h^{\otimes n}$ have a non-zero overlap. We define the effective intersection set $\Omega$ as the subset of measurement operators $g^w \in G$ that have non-zero overlap with $h^{\otimes n}$:
\begin{equation}
\Omega = \{g^w, w \in \{0,1\}^n \mid [g^w] \in \{[X], [Y], [Z]\}^{\otimes n} \}.
\end{equation}
Clearly, $\Omega$ is the set of all full-weight Pauli operators in $G$. As mentioned in the proof of Theorem~\ref{thm:nonadptive}, the maximal value of $\abs{\Omega}$ is $2^{n-1} + (n-1)\bmod 2$. For every $g^w\in \Omega$, we set $(-1)^{\Phi(w)} = 2^{-n}\tr(g^w (X+Y+Z)^{\otimes n})$ where $\Phi(w)\in \{0, 1\}$. Then,
\begin{equation}
\begin{split}
D_{\Cl}\big(\rho_0^{(n)}, \rho_1^{(n)}\big) = 2^{-n}3^{-n/2}\max_{\{g_i\}} \sum_{x \in \{0,1\}^n} \abs{\sum_{g^w\in \Omega}(-1)^{x\cdot w + \Phi(w)} }.
\end{split}
\end{equation}
Denote $f(x) = \sum_{g^w \in \Omega} (-1)^{x \cdot w + \Phi(w)}$. Then
\begin{equation}
\sum_x f(x)^2 = \sum_{w,v} \sum_x (-1)^{x\cdot (w+v)+\Phi(w)+\Phi(v)} = 2^n \sum_{w} (-1)^{\Phi(w)+\Phi(w)} = 2^n\abs{\Omega}.
\end{equation}
Applying the Cauchy--Schwarz inequality, we have that
\begin{equation}
\sum_{x \in \{0,1\}^n} \abs{f(x)} \leq \sqrt{2^n \sum_{x \in \{0,1\}^n} f(x)^2} = \sqrt{2^n \left(2^n |\Omega|\right)} = 2^n \sqrt{|\Omega|}\leq 2^n \sqrt{2^{n-1}+(n-1)\bmod 2}.
\end{equation}
This yields a strict upper bound on the non-adaptive Clifford distinguishability,
\begin{equation}
D_{\Cl}\big(\rho_0^{(n)}, \rho_1^{(n)}\big)\leq \sqrt{\frac{2^{n-1}+(n-1)\bmod 2}{3^n}}.
\end{equation}
To achieve the scaling of this distinguishability, one has to make $\abs{\Omega}$ as large as possible. A choice is $G = \langle \{ Y_j\prod_{1\leq i\leq n, i\neq j} X_i,  1\leq j\leq n\} \rangle$. The generator is equal to $g_j = -iZ_jX^{\otimes n}$. For $w=(w_1\cdots w_n)\in\F_2^n$, write $\abs{w}$ to denote the weight of $w$. Using $X^{\otimes n}Z_j=-Z_jX^{\otimes n}$, we obtain that
\begin{equation}
\begin{split}
g^w &= (-i)^\abs{w}(-1)^{\sum_{j=1}^n w_j\sum_{i<j}w_i}\left(\prod_{j=1}^n Z_j^{w_j}\right)\left(X^{\otimes n}\right)^\abs{w}\\
&= (-i)^\abs{w}(-1)^{\abs{w}(\abs{w}-1)/2}\left(\prod_{j=1}^n Z_j^{w_j}\right)\left(X^{\otimes n}\right)^\abs{w}\\
&=
\begin{cases}
\displaystyle
\bigotimes_{j=1}^n Z^{w_j},
& \abs{w}\ \text{even},\\[2mm]
\displaystyle
(-1)^{(\abs{w}-1)/2}
\bigotimes_{j=1}^n
\left(Y^{w_j}X^{1-w_j}\right),
& \abs{w}\ \text{odd}.
\end{cases}
\end{split}
\end{equation}
Consequently, every $g^w$ with odd-weight vector $w$ belongs to $\Omega$. For even $\abs{w}$, $g^w$ belongs to $\Omega$ only when $w=1^n$, which requires $n$ to be even. Therefore,
\begin{equation}
\Omega=
\begin{cases}
\{w\in\F_2^n:\abs{w}\ \text{odd}\},
& n\ \text{odd},\\
\{w\in\F_2^n:\abs{w}\ \text{odd}\}\cup\{1^n\},
& n\ \text{even},
\end{cases}
\end{equation}
and hence
\begin{equation}
\abs{\Omega}=
\begin{cases}
2^{n-1}, & n\ \text{odd},\\
2^{n-1}+1, & n\ \text{even}.
\end{cases}
\end{equation}
For odd-weight $w$, the phase is $(-1)^{\Phi(w)}=(-1)^{(\abs{w}-1)/2}$. The contribution of these elements to $f(x)$ is
\begin{equation}
\begin{split}
f_{\mathrm{odd}}(x) &= \sum_{\substack{w\in\F_2^n\\ \abs{w}\ \mathrm{odd}}} (-1)^{x\cdot w+(\abs{w}-1)/2}\\
&=
\operatorname{Im}
\left[
\prod_{j=1}^n\left(1+i(-1)^{x_j}\right)
\right]\\
&=
2^{n/2}
\sin\left[\frac{\pi}{4}\left(n-2\abs{x}\right)\right].
\end{split}
\end{equation}

When $n$ is odd, we have $f(x)=f_{\mathrm{odd}}(x)$ and $\abs{f(x)}=2^{(n-1)/2}$ for every $x$. Then, the non-adaptive Clifford distinguishability is lower bounded by
\begin{equation}
\begin{split}
D_{\Cl}(\rho_0^{(n)},\rho_1^{(n)}) &\geq 2^{-n}3^{-n/2}\sum_{x\in\F_2^n}\abs{f(x)}\\
&= 3^{-n/2}2^{(n-1)/2}\\
&=\frac{1}{\sqrt{2}}\left(\frac{2}{3}\right)^{n/2}.
\end{split}
\end{equation}
This attains the upper bound for odd $n$.

When $n$ is even, the additional element $w = 1^n$ satisfies $g^{1^n}=Z^{\otimes n}$ and $\Phi(1^n)=0$. Therefore,
\begin{equation}
f(x) = f_{\mathrm{odd}}(x)+(-1)^{\abs{x}}.
\end{equation}
Since $n$ is even, $f_{\mathrm{odd}}(x)=0$ for exactly half of the bit strings $x\in \F_2^n$, while $\abs{f_{\mathrm{odd}}(x)}=2^{n/2}$ for the other half. To evaluate the $\sum_x \abs{f(x)}$, we pair each $x$ with $\bar{x}=x+1^n$. Since $n$ is even,
\begin{equation}
f_{\mathrm{odd}}(\bar{x})=-f_{\mathrm{odd}}(x), \quad (-1)^{\abs{\bar{x}}}=(-1)^{\abs{x}}.
\end{equation}
Consequently,
\begin{equation}
\begin{split}
\abs{f(x)}+\abs{f(\bar{x})} &= \abs{f_{\mathrm{odd}}(x)+(-1)^{\abs{x}}} + \abs{-f_{\mathrm{odd}}(x)+(-1)^{\abs{x}}}\\
&= 2\max\left\{1,\abs{f_{\mathrm{odd}}(x)}\right\}.
\end{split}
\end{equation}
Then we obtain that
\begin{equation}
\begin{split}
2^{-n}\sum_{x\in\F_2^n}\abs{f(x)} &= 2^{-n-1}\sum_{x\in\F_2^n} \left(\abs{f(x)}+\abs{f(\bar{x})}\right)\\
&= 2^{-n}\sum_{x\in\F_2^n} \max\left\{1,\abs{f_{\mathrm{odd}}(x)}\right\}\\
&= \frac{1}{2}\left(1+2^{n/2}\right).
\end{split}
\end{equation}
Thus, for even $n\geq 2$, we have that
\begin{equation}
\begin{split}
D_{\Cl}\big(\rho_0^{(n)},\rho_1^{(n)}\big) \geq \frac{2^{n/2}+1}{2\cdot 3^{n/2}}.
\end{split}
\end{equation}
Meanwhile, for even $n$
\begin{equation}
D_{\Cl}\big(\rho_0^{(n)},\rho_1^{(n)}\big) \leq \sqrt{\frac{2^{n-1}+1}{3^n}}.
\end{equation}
This finishes the proof.
\end{proof}

Next we move on to \emph{adaptive} stabilizer operations. In general these can be more powerful than the non-adaptive ones (as we discussed above). To show that the constructed two states $\{\rho_0^{(n)}, \rho_1^{(n)}\}$ are indistinguishable against this stronger adversary, we need more insight into generic stabilizer operations and the structure of these two states.

Recall that using Proposition~\ref{prop:adaptive-ancilla-elimination}, the stabilizer ancillary state does not help with distinguishability. The question thus reduces to distinguishability under an adaptive stabilizer rank-one basis $\{\ket{\psi_i^{\mathcal{A}}}\}_{1\leq i\leq 2^n}$ within the $n$-qubit system. Note that the basis $\{\ket{\psi_i^{\mathcal{A}}}\}_{1\leq i\leq 2^n}$ may not correspond to a single set of mutually commuting Pauli operators or a syndrome measurement.

The main result of this work is to prove that under adaptive stabilizer rank-one basis measurement, the two states shown in Eqs.~\eqref{eq:nT0state} and~\eqref{eq:nT1state} have exponentially small distinguishability in qubit number $n$. To prove this result, we notice that
\begin{equation}
\rho_0^{(n)} - \rho_1^{(n)} = 2^{1-n} h^{\otimes n}.
\end{equation}
We now need to bound
\begin{equation}
D_{\SO}\big(\rho_0^{(n)}, \rho_1^{(n)}\big) = 2^{-n} \max_{\{\ket{\psi_i}\}}\sum_{i=1}^{2^n} \abs{\bra{\psi_i}h^{\otimes n}\ket{\psi_i}}.
\end{equation}
We will do this by decomposing $h^{\otimes n}$ into a summation of Clifford unitaries. We will then study the absolute average of the diagonal terms of a general Clifford operation $C$, which will allow us to bound each individual term in the aforementioned expansion.

We first present the following decomposition of $h$, which was discovered in Ref.~\cite{Bravyi2019simulationofquantum} in the context of the study of stabilizer rank of magic states:
\begin{equation}\label{eq:hdecompose}
h = cC_F + \Bar{c} C_F^2,\qquad c = \frac{1}{2} - \frac{i}{2\sqrt{3}},\quad C_F = e^{-i\pi/12}SH.
\end{equation}
Note that $\abs{c} = 1/\sqrt{3}$, $C_F^3 = I$, and $C_F$ is a Clifford gate that cyclically permutes the Paulis $X$, $Y$, and $Z$ (up to phases):
\begin{equation}
C_F X C_F^{\dagger} = Z,\quad C_F Y C_F^{\dagger} = X,\quad C_F Z C_F^{\dagger} = Y.
\end{equation}
Thus, $h^{\otimes n}$ has the following decomposition of Clifford unitaries
\begin{equation}
h^{\otimes n} = \sum_{s\in \{0, 1\}^n} c^{n-\abs{s}}\Bar{c}^{\abs{s}} C_F^{(s)},\quad C_F^{(s)} = \bigotimes_{i=1}^n C_F^{s_i+1}.
\end{equation}
Correspondingly, we have that
\begin{equation}
D_{\SO}\big(\rho_0^{(n)}, \rho_1^{(n)}\big) \leq 3^{-n/2} \max_{\{\ket{\psi_i}\}} \max_{s}\sum_{i=1}^{2^n} \abs{\bra{\psi_i}C_F^{(s)}\ket{\psi_i}}.
\end{equation}

The next step is to study the diagonal terms of $C_F^{(s)}$ under a stabilizer basis. Utilizing the Cauchy--Schwarz inequality, for any unitary $U$, we have that
\begin{equation}
\sum_{i} \abs{\bra{\psi_i} U\ket{\psi_i}}  \leq 2^{n/2} \sqrt{\sum_i \abs{\bra{\psi_i} U\ket{\psi_i}}^2},
\end{equation}
and thus that
\begin{equation}\label{eq:Clif2SOdisting}
D_{\SO}\big(\rho_0^{(n)}, \rho_1^{(n)}\big) \leq (2/3)^{n/2} \max_{\{\ket{\psi_i}\}} \max_{s} \sqrt{\sum_i \abs{\bra{\psi_i} C_F^{(s)}\ket{\psi_i}}^2}.
\end{equation}
For a non-adaptive stabilizer basis $\{\ket{\phi_i}\}$ related to a stabilizer group $\mathcal{S}$, and a Clifford unitary $C$, we define $\mathcal{S}_C = \{P\in \mathcal{S}, CPC^{\dagger} = \pm P\}$ to record all stabilizer Pauli operators invariant under $C$. For any $P\in \mathcal{S}_C$, we use $\eta_C(P)$ to denote the phase of Pauli operators after transformation of $C$, $CPC^{\dagger} = \eta_C(P)P$. Then, expanding $\ketbra{\phi_i} = \frac{1}{2^n}\sum_{P \in \mathcal{S}} s_i(P) P$, we obtain that
\begin{equation}
\begin{split}
\sum_i \abs{\bra{\phi_i} C \ket{\phi_i}}^2
&= \sum_i \Tr(C\ketbra{\phi_i}C^\dagger \ketbra{\phi_i}) \\
&= \frac{1}{4^n} \sum_{P,Q \in \mathcal{S}} \left(\sum_i s_i(P) s_i(Q)\right) \Tr(CPC^\dagger Q) \\
&= \frac{1}{2^n} \sum_{P \in \mathcal{S}} \Tr(CPC^\dagger P)
= \sum_{P \in \mathcal{S}_C} \eta_C(P).
\end{split}
\end{equation}
Here, the third equality follows from $\sum_i s_i(P)s_i(Q) = \sum_i \bra{\phi_i}PQ\ket{\phi_i} = \Tr(PQ) = 2^n\delta_{P,Q}$. The last equality uses the fact that $CPC^\dagger$ is a Pauli operator, so $\Tr(CPC^\dagger P) = 2^n \eta_C(P)$ if $P \in \mathcal{S}_C$ and $0$ otherwise.

Furthermore, $\mathcal{S}_C$ is a subgroup of $\mathcal{S}$. For any $P, Q \in \mathcal{S}_C$, $C(PQ)C^\dagger = \eta_C(P)\eta_C(Q)PQ = \eta_C(PQ)PQ$. Then $\eta_C : \mathcal{S}_C \to \{\pm 1\}$ is a group homomorphism. If $\eta_C \equiv 1$, the sum equals $\abs{\mathcal{S}_C} = 2^{\dim \mathcal{S}_C}$. Otherwise, choosing any $P_0 \in \mathcal{S}_C$ with $\eta_C(P_0) = -1$ gives $\sum_{P\in\mathcal{S}_C}\eta_C(P) = \sum_{P\in\mathcal{S}_C}\eta_C(P_0 P) = -\sum_{P\in\mathcal{S}_C}\eta_C(P)$, so the sum vanishes. Hence, $\sum_i \abs{\bra{\phi_i} C \ket{\phi_i}}^2 \in \{0, 2^{\dim \mathcal{S}_C}\}$.

Since $C_F$ cyclically permutes $X$, $Y$, and $Z$, we have that $C_F^{(s)} [P] C_F^{(s)\dagger} = [P]\Rightarrow [P] = [I]$. Thus, $\dim \mathcal{S}_{C_F^{(s)}} = 0$ for any stabilizer group $\mathcal{S}$ and bit string $s$. Then $\sum_{i} \abs{\bra{\phi_i} C_F^{(s)}\ket{\phi_i}}^2 \leq 1$, and $D_{\Cl}(\rho_0^{(n)}, \rho_1^{(n)})\leq (2/3)^{n/2}$, reproving with Proposition~\ref{prop:nonadaptive}. For a general adaptive stabilizer basis $\{\ket{\psi_i}\}$, there is no simple analytic characterization of $\sum_i \abs{\bra{\psi_i} C\ket{\psi_i}}^2$. By carefully studying the trajectory of the Clifford adaptive measurement, we obtain the following general bound, which applies to any Clifford $C$ satisfying a cyclicity condition.

\begin{lemma}\label{lem:CliffordDistinguish}
Consider an $n$-qubit Clifford gate $C$ such that for every Pauli operator $P$, $C [P] C^{\dagger} = [P]\Rightarrow [P] = [I]$. Define the maximum Pauli cyclic dimension of $C$ as
\begin{equation}
\ell(C) = \min\left\{\ell\in\mathbb{N}: \forall P\in\Pa_n,\abs{\langle[C^jPC^{\dagger j}]:j\in\mathbb{Z}\rangle}\leq 2^{\ell} \right\}.
\end{equation}
Then for every adaptive stabilizer basis $\{\ket{\psi_i}\}$,
\begin{equation}
\sum_i \abs{\bra{\psi_i} C\ket{\psi_i}}^2\leq 2^{n - \lceil n/\ell(C) \rceil}.
\end{equation}
\end{lemma}

\begin{proof}[Proof of Lemma~\ref{lem:CliffordDistinguish}]
In the following, we use $\ell$ to denote $\ell(C)$ and omit the corresponding Clifford gate for simplicity. Note that the adaptive stabilizer basis $\{\ket{\psi_i}\}$ is labeled by measurement outcome $i = (i_1 \cdots i_n)\in \{0, 1\}^n$ where $i_j$ is the outcome of $j$-th round measurement. The corresponding sequence of Pauli measurements is denoted as
\begin{equation}
\big\{P^{(1)}, P^{(2)}_{i_1}, \cdots, P^{(n)}_{i_1\cdots i_{n-1}}\big\}.
\end{equation}
Note that the $j$-th round measurement $P^{j}$ depends on the measurement outcome $i_1\cdots i_{j-1}$, and the Pauli operators within $\big\{P^{(1)}, P^{(2)}_{i_1}, \cdots, P^{(n)}_{i_1\cdots i_{n-1}}\big\}$ commute with each other. Denote that $a_r = i_1\cdots i_r$, and define the projector after $r$-th round measurements as
\begin{equation}\label{eq:brachprojector}
\Pi_{a_r} = \prod_{j=1}^r \frac{I + (-1)^{i_j}P^{(j)}_{i_1\cdots i_{j-1}}}{2} = \prod_{j=1}^r \frac{I + (-1)^{i_j}P^{(j)}_{a_{j-1}}}{2}.
\end{equation}
The final basis state $\ket{\psi_i}$ corresponds to the case that $r = n$:
\begin{equation}
\ketbra{\psi_i} = \Pi_{a_n} = \prod_{j=1}^n \frac{I + (-1)^{i_j}P^{(j)}_{i_1\cdots i_{j-1}}}{2} = \prod_{j=1}^n \frac{I + (-1)^{i_j}P^{(j)}_{a_{j-1}}}{2}.
\end{equation}
Thus, our target is expressed as
\begin{equation}
\sum_i \abs{\bra{\psi_i} C\ket{\psi_i}}^2 = \sum_{a_n\in \{0,1\}^n} \tr( \Pi_{a_n} C \Pi_{a_n} C^{\dagger} ).
\end{equation}

Based on Eq.~\eqref{eq:brachprojector}, we have a direct relation between projectors in two contiguous measurements:
\begin{equation}
\Pi_{a_r} = \Pi_{a_r0} + \Pi_{a_r1}.
\end{equation}
More specifically, $\Pi_{a_r0} = \Pi_{a_r}(I+P^{(r+1)}_{a_r})/2$ and $\Pi_{a_r1} = \Pi_{a_r}(I-P^{(r+1)}_{a_r})/2$. Thus,
\begin{equation}\label{eq:mergeprojector}
\begin{split}
&\tr( \Pi_{a_r} C \Pi_{a_r} C^{\dagger} )\\
=& \tr( \Pi_{a_r0} C \Pi_{a_r0} C^{\dagger} ) + \tr( \Pi_{a_r0} C \Pi_{a_r1} C^{\dagger} ) + \tr( \Pi_{a_r1} C \Pi_{a_r0} C^{\dagger} ) + \tr( \Pi_{a_r1} C \Pi_{a_r1} C^{\dagger} )\\
\geq &  \tr( \Pi_{a_r0} C \Pi_{a_r0} C^{\dagger} ) + \tr( \Pi_{a_r1} C \Pi_{a_r1} C^{\dagger} ).
\end{split}
\end{equation}
The last inequality utilizes the fact that $\Pi_{a_r0}$ and $\Pi_{a_r1}$ are both positive semidefinite and also remain positive semidefinite after Clifford conjugation. The inner product between two projectors is always non-negative.

Equation~\eqref{eq:mergeprojector} naturally implies that
\begin{equation}
\sum_i \abs{\bra{\psi_i} C\ket{\psi_i}}^2 = \sum_{a_n\in \{0,1\}^n} \tr( \Pi_{a_n} C \Pi_{a_n} C^{\dagger} )\leq \tr\big( CC^{\dagger}\big)\leq 2^{n}.
\end{equation}
This is a trivial bound for any Clifford gate $C$.
Note however, that the value of the sum $\tr( \Pi_{a_r0} C \Pi_{a_r0} C^{\dagger} ) + \tr( \Pi_{a_r1} C \Pi_{a_r1} C^{\dagger} )$ can be as small as $\frac{1}{2} \tr( \Pi_{a_r} C \Pi_{a_r} C^{\dagger} )$. To prove a tighter bound than the one above we seek to show that this ``halving'' happens at some extensive number of rounds.


To show this, we begin by expressing the difference:
\begin{equation}\label{eq:subtractprojector}
\begin{split}
&\tr( \Pi_{a_r0} C \Pi_{a_r0} C^{\dagger} ) + \tr( \Pi_{a_r1} C \Pi_{a_r1} C^{\dagger} ) - \frac{1}{2}\tr( \Pi_{a_r} C \Pi_{a_r} C^{\dagger} )\\
=& \frac{1}{2}\left(\tr( \Pi_{a_r0} C \Pi_{a_r0} C^{\dagger} ) + \tr( \Pi_{a_r1} C \Pi_{a_r1} C^{\dagger} ) - \tr( \Pi_{a_r0} C \Pi_{a_r1} C^{\dagger} ) - \tr( \Pi_{a_r1} C \Pi_{a_r0} C^{\dagger} ) \right)\\
= & \frac{1}{2} \tr( (\Pi_{a_r0}-\Pi_{a_r1}) C (\Pi_{a_r0}-\Pi_{a_r1}) C^{\dagger} )\\
= & \frac{1}{2} \tr( \Pi_{a_r}P^{(r+1)}_{a_r} C \Pi_{a_r}P^{(r+1)}_{a_r} C^{\dagger}).
\end{split}
\end{equation}
Let us now attempt to formulate a sufficient condition for the vanishing of this difference. After fixing some length $r$ sequence of Pauli measurements $a_r$, we denote the group generated by the first $r$ (signed) Pauli operators as $\mathcal{S}_{a_r}$,
\begin{equation}
\mathcal{S}_{a_r} = \langle \{(-1)^{i_1}P^{(1)}, (-1)^{i_2}P^{(2)}_{a_1}, \cdots, (-1)^{i_r}P^{(r)}_{a_{r-1}}\} \rangle,
\end{equation}
where the phase associated with the measurement outcome is also considered. Then the projector in Eq.~\eqref{eq:brachprojector} can be reformulated as
\begin{equation}
\Pi_{a_r} = \frac{1}{2^r}\sum_{g\in \mathcal{S}_{a_r}} g.
\end{equation}
We can thus expand the difference to obtain
\begin{equation}
\begin{split}
\tr( \Pi_{a_r}P^{(r+1)}_{a_r} C \Pi_{a_r}P^{(r+1)}_{a_r} C^{\dagger}) =
\frac{1}{2^{2r}}\sum_{g,h\in \mathcal{S}_{a_r}}\tr(  g P^{(r+1)}_{a_r} C h P^{(r+1)}_{a_r} C^{\dagger} ).
\end{split}
\end{equation}
Because of the orthogonality of Pauli operators on the trace, the terms in this sum are only nonzero when $[g P^{(r+1)}_{a_r}] = [C h P^{(r+1)}_{a_r} C^{\dagger}]$ or equivalently $[ChC^{\dagger} g] = [CP^{(r+1)}_{a_r} C^{\dagger} P^{(r+1)}_{a_r}]$. We will now show that this equality implies that $P^{(r+1)}$ can be generated (as a group element) by the group $\mathcal{S}_{a_r}$, rotated by powers of $C$, i.e.
\begin{equation}
[P^{(r+1)}_{a_r}]\in \mathcal{K}_{a_r} \coloneqq \langle[C^j{P}C^{\dagger j}]:j\in\mathbb{Z}, P\in \mathcal{S}_{a_r}\rangle.
\end{equation}

Note that $\mathcal{K}_{a_r}$ is the smallest group containing $C\mathcal{S}_{a_r} C^{\dagger} \mathcal{S}_{a_r}$ and invariant under conjugation with $C$. This property implies that $\mathcal{K}_{a_r} = \{C[P]C^{\dagger}[P], [P]\in \mathcal{K}_{a_r}\}$ as shown below. Since $C\mathcal{K}_{a_r} C^{\dagger} = \mathcal{K}_{a_r}$, we have
\begin{equation}
\{C[P]C^{\dagger}[P], [P]\in \mathcal{K}_{a_r}\}\subseteq \mathcal{K}_{a_r}.
\end{equation}
Meanwhile, for any $[P_1], [P_2]\in \mathcal{K}_{a_r}$
\begin{equation}
C[P_1]C^{\dagger}[P_1] = C[P_2]C^{\dagger}[P_2] \Rightarrow [P_1] = [P_2].
\end{equation}
Thus, the map
\begin{equation}
\begin{split}
f:\ &\mathcal{K}_{a_r}\rightarrow \mathcal{K}_{a_r}\\ &[P]\mapsto C[P]C^{\dagger}[P],
\end{split}
\end{equation}
is bijective. Then, we obtain that
\begin{equation}
[CP^{(r+1)}_{a_r} C^{\dagger} P^{(r+1)}_{a_r}] = [ChC^{\dagger} g]\in \mathcal{K}_{a_r} \Rightarrow [P^{(r+1)}_{a_r}]\in \mathcal{K}_{a_r}.
\end{equation}

This gives us a sufficient condition for the vanishing of Eq.~\eqref{eq:subtractprojector} that is in some sense purely combinatorial. In particular $[P^{(r+1)}_{a_r}]\notin \mathcal{K}_{a_r}$ implies that
\begin{equation}
\tr( \Pi_{a_r0} C \Pi_{a_r0} C^{\dagger} ) + \tr( \Pi_{a_r1} C \Pi_{a_r1} C^{\dagger} ) = \frac{1}{2}\tr( \Pi_{a_r} C \Pi_{a_r} C^{\dagger} ).
\end{equation}

As a quick summary, our target $\sum_{a_n\in \{0,1\}^n} \tr( \Pi_{a_n} C \Pi_{a_n} C^{\dagger} )$ is the sum of values corresponding to all leaf nodes $a_n$. When merging two leaf nodes $a_r0$ and $a_r1$ into the parent node $a_r$, the sum value does not increase and would be reduced by half if $[P^{(r+1)}_{a_r}]\notin \mathcal{K}_{a_r}$. We illustrate this picture in Fig.~\ref{fig:stabilizer-tree-contraction}.

\begin{figure}[!htbp]
\centering
\includegraphics[width=0.95\linewidth]{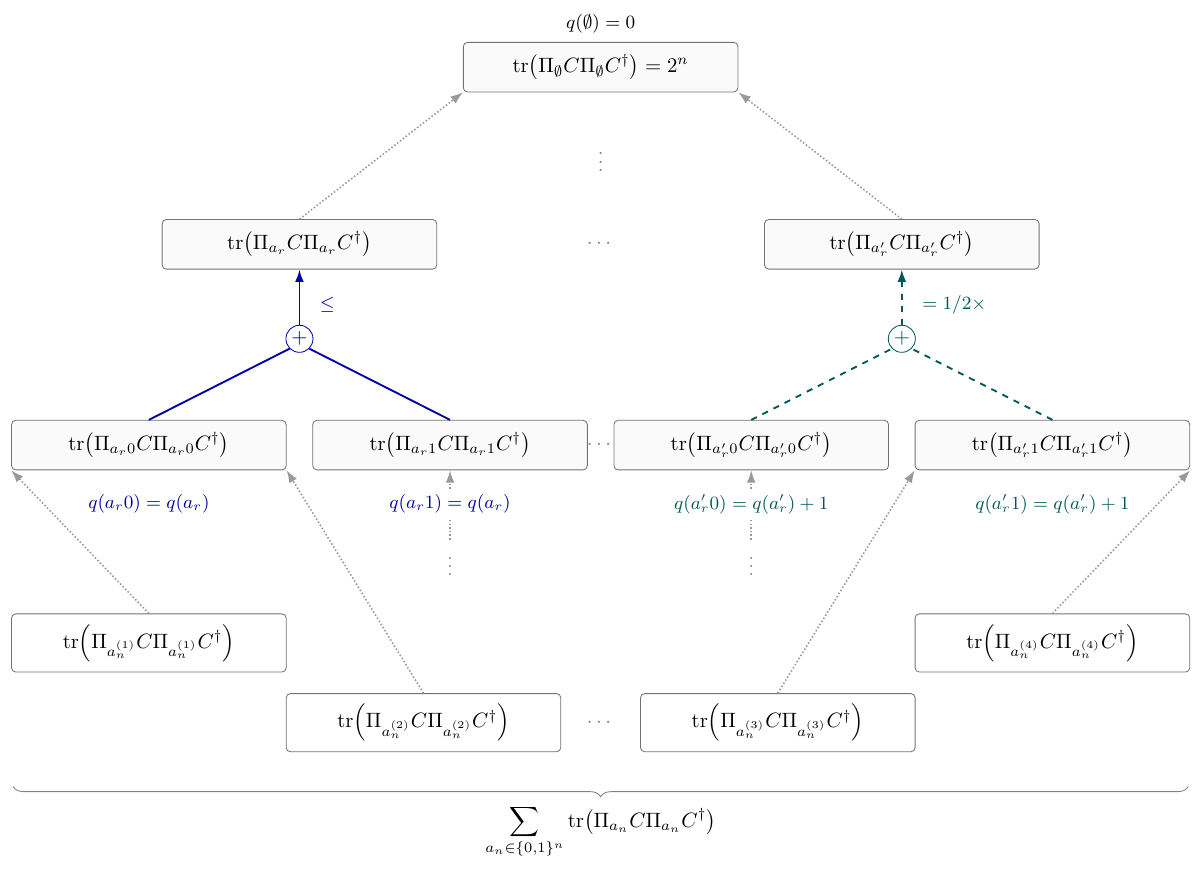}
\caption{Backward contraction of the measurement tree. The sum value of $\tr( \Pi_{a_r0} C \Pi_{a_r0} C^{\dagger} )$ and $\tr( \Pi_{a_r1} C \Pi_{a_r1} C^{\dagger} )$ is always smaller than their parent node $\tr( \Pi_{a_r} C \Pi_{a_r} C^{\dagger})$ and will be exactly $1/2$ the parent node value whenever $[P^{(r+1)}_{a_r}]\notin \mathcal{K}_{a_r}$. We use $q(a_r) = \abs{\left\{1\leq j\leq r, [P^{(j)}_{a_{j-1}}]\notin\mathcal{K}_{a_{j-1}} \right\}}$ to record the number of times a ``halving" happens when walking along the binary tree from the root to a level $r$ node. Thanks to Eq.~\eqref{eq:unifiedprojector}, we have $\sum_{a_n\in \{0,1\}^n} 2^{q(a_n)}\tr( \Pi_{a_n} C \Pi_{a_n} C^{\dagger} )\leq 2^n$. Together with $q(a_n)\geq\lceil n/\ell\rceil$, this gives the upper bound $2^{n-\lceil n/\ell\rceil}$ of our target.}
\label{fig:stabilizer-tree-contraction}
\end{figure}

It remains to show that for all possible sequences of Pauli measurements, the condition $[P^{(r+1)}_{a_r}]\notin \mathcal{K}_{a_r}$ happens often (thus leading to a suppression of distinguishability along that sequence). Note that if $[[P^{(r+1)}_{a_r}]\in \mathcal{K}_{a_r}]$, then $\mathcal{K}_{a_{r+1}} = \mathcal{K}_{a_r}$. On the other hand, after the final measurement we have specified a pure stabilizer state and thus  $\mathcal{K}_{a_n}$ must contain a stabilizer group $\mathcal{S}_{a_n}$ of size $2^n$. We will show that $\mathcal{K}_{a_r}$ can only grow by a constant factor at each round (this is where the cyclic dimension comes into play). These two facts combined imply there must be many rounds $r$ satisfying $[P^{(r+1)}_{a_r}]\notin \mathcal{K}_{a_r}$.

To make the above argument rigorous, we denote $\mathcal{K}_{\emptyset} = \{[I]\}$. Let $q(a_r)$ record the number of these cases along the branch $a_r = i_1\cdots i_r$:
\begin{equation}
q(a_r) = \abs{\left\{1\leq j\leq r, [P^{(j)}_{a_{j-1}}]\notin \mathcal{K}_{a_{j-1}} \right\} }.
\end{equation}
For the boundary $a_0 = \emptyset$, we have that $q(a_0) = 0$. Since Clifford gate $C$ has a maximum Pauli cyclic dimension $\ell$, we have that
\begin{equation}
\abs{\mathcal{K}_{a_r}}\leq 2^{\ell q(a_r)}.
\end{equation}
Meanwhile,
\begin{equation}
\abs{\mathcal{K}_{a_n}}\geq \abs{\mathcal{S}_{a_n}}\geq 2^{n}.
\end{equation}
This implies that
\begin{equation}
q(a_n)\geq \lceil \frac{n}{\ell}\rceil.
\end{equation}
Meanwhile, Eqs.~\eqref{eq:mergeprojector} and~\eqref{eq:subtractprojector} can be unified as below,
\begin{equation}\label{eq:unifiedprojector}
2^{q(a_r0)}\tr( \Pi_{a_r0} C \Pi_{a_r0} C^{\dagger} ) + 2^{q(a_r1)}\tr( \Pi_{a_r1} C \Pi_{a_r1} C^{\dagger} ) \leq 2^{q(a_r)}\tr( \Pi_{a_r} C \Pi_{a_r} C^{\dagger} ).
\end{equation}
When $[P^{(r+1)}_{a_{r}}]\in \mathcal{K}_{a_{r}}$, $q(a_r0) = q(a_r1) = q(a_r)$ and Eq.~\eqref{eq:unifiedprojector} reduces to Eq.~\eqref{eq:mergeprojector}. Otherwise, $q(a_r0)-q(a_r) = q(a_r1) - q(a_r) = 1$, and Eq.~\eqref{eq:unifiedprojector} reduces to Eq.~\eqref{eq:subtractprojector}.

Thus,
\begin{equation}
\begin{split}
\sum_i \abs{\bra{\psi_i} C\ket{\psi_i}}^2 &= \sum_{a_n\in \{0,1\}^n} \frac{2^{q(a_n)}}{2^{q(a_n)}}\tr( \Pi_{a_n} C \Pi_{a_n} C^{\dagger} )\\
&\leq 2^{-\lceil \frac{n}{\ell}\rceil}\sum_{a_n\in \{0,1\}^n} 2^{q(a_n)}\tr( \Pi_{a_n} C \Pi_{a_n} C^{\dagger})\\
&\leq 2^{-\lceil \frac{n}{\ell}\rceil} 2^{q(a_0)}\tr CC^{\dagger}\\
&\leq 2^{n-\lceil \frac{n}{\ell}\rceil}.
\end{split}
\end{equation}

\end{proof}

Thanks to the cyclical permutation property of $C_F$, we have that $\ell\big(C_F^{(s)}\big) = 2$ for any bit string $s$. Then for every adaptive stabilizer basis $\{\ket{\psi_i}\}$,
\begin{equation}
\sum_i \abs{\bra{\psi_i} C_F^{(s)}\ket{\psi_i}}^2\leq 2^{n/2}.
\end{equation}
Substituting it into Eq.~\eqref{eq:Clif2SOdisting}, we get the exponentially small upper bound on the distinguishability for states $\rho_b^{(n)} = 2^{-n} [ I+(-1)^b h^{\otimes n} ]$ under any adaptive Clifford circuits. Recall that a lower bound $\Theta((\frac{2}{3})^{n/2})$ can be obtained by the non-adaptive Clifford strategy. One can further use a pairwise adaptive measurement strategy to get a lower bound of $(\frac{2}{3})^{\lceil n/2\rceil}$, which gives the following main result.

\begin{theorem}[Exponential Clifford data hiding]
\label{thm:mainadaptive}
For any $n$-qubit system, set $\rho_b^{(n)} = 2^{-n} [I+(-1)^b h^{\otimes n} ]$, $b\in \{0, 1\}$, $h = (X+Y+Z)/\sqrt{3}$, we have that
\begin{equation}\label{eq:mainbound}
\frac{2^{\lfloor n/2\rfloor}}{3^{n/2}} \leq D_{\SO} \big(\rho_0^{(n)},\rho_1^{(n)}\big) \leq \left(\frac{8}{9}\right)^{n/4}.
\end{equation}
In particular, for even $n$, the lower bound equals $(2/3)^{n/2}$.
\end{theorem}

\begin{proof}[Proof of Theorem~\ref{thm:mainadaptive}]
The upper bound follows from the preceding argument. To attain the lower bound for even $n$, divide the input qubits into $n/2$ pairs. On each pair, first measure $XX$. If the outcome is $+1$, measure $YZ$; if it is $-1$, measure $YY$. Both second measurements commute with $XX$. Taking the sign of the second outcome as the output for that pair realizes the observable
\begin{equation}\label{eq:feedback-pair-observable}
A_2 = \frac{I+XX}{2}YZ+\frac{I-XX}{2}YY = \frac{1}{2}(YY+YZ+ZY+ZZ).
\end{equation}
Apply this protocol to each pair, collect all the measurement outcomes, and output the guess $\hat b$ such that $(-1)^{\hat b}$ equals the product of the pair outcomes. It is equivalent to measuring $A_2^{\otimes n/2}$, with projection to $\big(I\pm A_2^{\otimes n/2}\big)/2$. Since $\rho_0^{(n)}-\rho_1^{(n)} = 2^{1-n}h^{\otimes n}$, the discrimination bias gives
\begin{equation}\label{eq:feedback-pair-product-bound}
\begin{aligned}
D_{\SO}\big(\rho_0^{(n)},\rho_1^{(n)}\big)
&\geq 2^{-n}\abs{\tr\left[A_2^{\otimes n/2}h^{\otimes n}\right]}\\
&= \left[\frac{1}{4}\tr(A_2h^{\otimes2})\right]^{n/2}\\
&= \left(\frac{2}{3}\right)^{n/2}.
\end{aligned}
\end{equation}

For odd $n$, apply the same protocol to $(n-1)/2$ pairs, measure $X$ on the remaining qubit, and multiply the output signs, which is equivalent to measuring $A_2^{\otimes (n-1)/2}\otimes X$. Since $\tr(Xh)/2 = 1/\sqrt{3}$, the resulting distinguishability gives
\begin{equation}
D_{\SO}(\rho_0^{(n)},\rho_1^{(n)})\geq \left(\frac{2}{3}\right)^{(n-1)/2}\frac{1}{\sqrt{3}} = \frac{2^{\lfloor n/2\rfloor}}{3^{n/2}}.
\end{equation}
This proves the lower bound for every $n\geq 1$.
\end{proof}

\subsection{Separation among three measurement classes}
We now combine the constructions in the previous two subsections and construct a one-bit data hiding protocol with mixed stabilizer states, which establishes a strict hierarchy of discrimination among non-adaptive Clifford, adaptive Clifford, and general measurements.

The idea is to combine the constructions of $\sigma^{(m)}$ in Eq.~\eqref{eq:feedback-flagged-states} and $\rho^{(n)}$ in Eq.~\eqref{eq:mainstates}. Take $m\geq 1$ and even $n\geq 2$, we encode the classical bit $b$ in the parity of the labels of $\sigma^{(m)}$ and $\rho^{(n)}$. The encoding state is defined as
\begin{equation}\label{eq:feedback-combined-states}
\Omega_b^{(m,n)} = \frac{1}{2}\sum_{a=0}^1\sigma_a^{(m)}\otimes\rho_{a\oplus b}^{(n)}.
\end{equation}
Since $\sigma^{(m)}$ and $\rho^{(n)}$ are both stabilizer states, $\Omega_b^{(m,n)}$ is also a stabilizer state. The total number of qubits is $N = 3m+n$. The labels of two parts, $a$ and $a\oplus b$, are both uniformly and randomly distributed in $\{0, 1\}$. The hidden message is stored in the correlations between the two parts. Based on this parity construction, we obtain the following distinguishability hierarchy.

\begin{theorem}[Mixed stabilizer state encoding with distinguishability hierarchy]\label{thm:feedback-separation}
For every $m\geq1$ and even $n\geq2$, the states $\Omega_0^{(m,n)}$ and $\Omega_1^{(m,n)}$ are orthogonal mixed stabilizer states. Their distinguishability satisfies
\begin{align}\label{eq:feedback-three-way}
\frac{1}{2}\left(\frac{2}{3}\right)^{m+n/2}\left(\frac{3}{2\sqrt{2}}\right)^{\min\{m,n\}}\leq D_{\Cl}\big(\Omega_0^{(m,n)},\Omega_1^{(m,n)}\big) &\leq \left(\frac{2}{3}\right)^{m+n/2}\left(\frac{3}{2\sqrt{2}}\right)^{\min\{m,n\}}\\
\left(\frac{2}{3}\right)^{n/2} \leq D_{\SO}\big(\Omega_0^{(m,n)},\Omega_1^{(m,n)}\big) &\leq \left(\frac{8}{9}\right)^{n/4},\\
D(\Omega_0^{(m,n)},\Omega_1^{(m,n)}) &= 1.
\end{align}
When $m=n$, $D_{\Cl}\big(\Omega_0^{(m,n)},\Omega_1^{(m,n)}\big) = 3^{-n/2}$ exactly.
\end{theorem}

\begin{proof}
The orthogonality of $\Omega_b^{(m, n)}$ follows from the orthogonality of $\sigma_0^{(m)}$ and $\sigma_1^{(m)}$ or $\rho_0^{(n)}$ and $\rho_1^{(n)}$. We have that $\tr \Omega_0^{(m, n)}\Omega_1^{(m, n)} = 0$. Clearly, their unrestricted distinguishability equals one.

The adaptive bound follows by reducing the joint discrimination problem to the original hiding states $\rho_0^{(n)}$ and $\rho_1^{(n)}$. We write
\begin{equation}\label{eq:feedback-parity-difference}
\Omega_0-\Omega_1 = \frac{1}{2}(\sigma_0-\sigma_1)\otimes(\rho_0-\rho_1).
\end{equation}
The triangle inequality gives
\begin{equation}\label{eq:feedback-adaptive-reduction-proof}
\begin{aligned}
D_{\SO}(\Omega_0,\Omega_1)&\leq \frac{1}{2}\sum_{a=0}^1 D_{\SO}(\sigma_a\otimes\rho_0,\sigma_a\otimes\rho_1)\\
&= D_{\SO}(\rho_0,\rho_1),
\end{aligned}
\end{equation}
where the equality uses the fact that each $\sigma_a$ is a free stabilizer state. Conversely, an adaptive receiver can recover $a$ perfectly from the first $3m$ qubits by measuring $\sigma^{(m)}_a$, applying an optimal discrimination measurement to the last $n$ qubits to distinguish the $\rho^{(n)}_{a\oplus b}$ part, and taking the parity of the two answers. This reduces the problem to distinguishing two uniformly distributed states $\rho_0^{(n)}$ and $\rho_1^{(n)}$. Consequently,
\begin{equation}\label{eq:feedback-unassisted-reduction}
D_{\SO}\big(\Omega_0^{(m,n)},\Omega_1^{(m,n)}\big) = D_{\SO}\big(\rho_0^{(n)},\rho_1^{(n)}\big).
\end{equation}
The adaptive bound now follows from Theorem~\ref{thm:mainadaptive}.

We next bound the non-adaptive distinguishability. Let $F$ be the system containing the classical label $s$, $A$ the remaining $m$-qubit system of $\sigma^{(m)}$, and $B$ the $n$-qubit system of $\rho^{(n)}$. Since $\Omega_0^{(m,n)}$ and $\Omega_1^{(m,n)}$ are diagonal on $F$, the argument in the proof of Theorem~\ref{thm:nonadptive} also applies and shows that the optimal non-adaptive Clifford measurement is to measure $F$ in the computational basis and $AB$ in a fixed stabilizer syndrome basis $\{\Pi_x\}$. Particularly, for each $s$, the state difference on $AB$ is $\frac{2}{3^m2^{m+n}}P_s\otimes h^{\otimes n}$. Thus, we have
\begin{equation}\label{eq:feedback-fixed-syndrome-bias}
D_{\Cl}(\Omega_0^{(m,n)},\Omega_1^{(m,n)}) = \frac{1}{3^m2^{m+n}}\max_{\{\Pi_x\}}\sum_{x,s} \abs{\tr\left[\Pi_x(P_s\otimes h^{\otimes n})\right]}, \quad P_s \in \{X, Y, Z\}^{\otimes m}, x\in\{0,1\}^{m+n}.
\end{equation}
To evaluate the above term, we expand $\Pi_x$ using Pauli operators. Suppose the stabilizer group corresponding to $\Pi_x$ is $\mathcal{S} = \langle g_1, g_2, \cdots, g_{m+n}\rangle$, and set $g^w = \prod_{j=1}^{m+n} g_j^{w_j}$ for $w\in \{0, 1\}^{m+n}$. Then
\begin{align}
\Pi_x &= 2^{-m-n}\sum_{w\in \{0, 1\}^{m+n}} (-1)^{x\cdot w}g^w,\\
\tr\left[\Pi_x(P_s\otimes h^{\otimes n})\right] &= 2^{-m-n}3^{-n/2}\sum_{w\in \{0, 1\}^{m+n}} (-1)^{x\cdot w} \tr\left[ g^w (P_s\otimes (X+Y+Z)^{\otimes n})\right].
\end{align}
Write $g^w=P_w\otimes Q_w$, where $P_w$ acts on $A$, $Q_w$ acts on $B$, and the overall sign is included in $Q_w$. Clearly, only when $P_w = P_s$ and $Q_w$ is a full-weight Pauli operator, $\tr\left[ g^w (P_s\otimes h^{\otimes n})\right]$ is nonzero. In this case, set
\begin{equation}
(-1)^{\Phi(w)} = 2^{-m-n}\tr\left[ g^w (P_s\otimes (X+Y+Z)^{\otimes n})\right].
\end{equation}
Thus,
\begin{equation}
\tr\left[\Pi_x(P_s\otimes h^{\otimes n})\right] = 3^{-n/2}\sum_{w\in \{0, 1\}^{m+n}, P_w = P_s, Q_w\in \{X, Y, Z\}^{\otimes n}} (-1)^{x\cdot w + \Phi(w)}.
\end{equation}
\begin{equation}\label{eq:feedback-fixed-second-moment}
\begin{split}
\sum_x\abs{\tr\left[\Pi_x(P_s\otimes h^{\otimes n})\right]}^2 &= 3^{-n}\sum_x \sum_{w,v} (-1)^{x\cdot (w+v)+\Phi(w)+\Phi(v)}\\
&= \frac{2^{m+n}}{3^n}\sum_{w=v} (-1)^{\Phi(w)+\Phi(v)}\\
&= \frac{2^{m+n}}{3^n}\sum_{w\in \{0, 1\}^{m+n}, P_w = P_s, Q_w\in \{X, Y, Z\}^{\otimes n}} 1\\
&= \frac{2^{m+n}}{3^n}\abs{\{w: P_w = P_s, Q_w\in \{X, Y, Z\}^{\otimes n}\} }.
\end{split}
\end{equation}
To count the number of $w$ in the summation, we define two subgroups of the stabilizer group. Particularly, here we count the Pauli operators modulo the phase. Define $\mathcal{G} = \{[g], g\in \mathcal{S}\}$, and
\begin{align}
\mathcal{G}_A &= \{[P]: \exists Q, [P\otimes Q]\in \mathcal{G}\};\\
\mathcal{G}_B &= \{[Q]: [I\otimes Q]\in \mathcal{G}\}.
\end{align}
For $[P_s]\in\mathcal G_A$, fix $Q_s$ satisfying that $[P_s\otimes Q_s]\in\mathcal G$. By direct multiplication, $[P_s\otimes Q]\in\mathcal{G}$ if and only if $[Q]\in[Q_s]\mathcal{G}_B$. Hence,
\begin{equation}\label{eq:feedback-surviving-Paulis}
\abs{\left\{w:P_w=P_s,\;Q_w\in\{X,Y,Z\}^{\otimes n}\right\}} =
\begin{cases}
\abs{\left\{Q\in\{X,Y,Z\}^{\otimes n}:[Q]\in[Q_s]\mathcal G_B\right\}}, & [P_s]\in\mathcal G_A,\\
0, & [P_s]\notin\mathcal G_A.
\end{cases}
\end{equation}
Particularly, $\abs{\left\{Q\in\{X,Y,Z\}^{\otimes n}:[Q]\in[Q_s]\mathcal G_B\right\}}\leq \abs{\mathcal{G}_B}$. Cauchy--Schwarz and Eq.~\eqref{eq:feedback-fixed-second-moment} therefore give
\begin{equation}
\begin{split}
D_{\Cl}(\Omega_0^{(m,n)},\Omega_1^{(m,n)})&= \frac{1}{3^m2^{m+n}}\max_{\{\Pi_x\}}\sum_{s,x}\abs{\tr\left[\Pi_x(P_s\otimes h^{\otimes n})\right]}\\
&\leq \frac{1}{3^m}\max_{\{\Pi_x\}}\sum_s\left(2^{-m-n}\sum_x\abs{\tr\left[\Pi_x(P_s\otimes h^{\otimes n})\right]}^2\right)^{1/2}\\
&= \frac{1}{3^{m+n/2}}\max_{\mathcal G}\sum_s\sqrt{\abs{\left\{w:P_w=P_s,\;Q_w\in\{X,Y,Z\}^{\otimes n}\right\}}}\\
&\leq \frac{1}{3^{m+n/2}}\max_{\mathcal G}\sqrt{\abs{\mathcal G_B}}\abs{\left\{s:[P_s]\in\mathcal G_A\right\}}.
\end{split}
\end{equation}
Note that $\mathcal{G}_A\cong \mathcal{G}/\mathcal{G}_B$. Write $\abs{\mathcal G_B}=2^{n-e}$, then $\abs{\mathcal G_A} = \frac{\abs{\mathcal G}}{\abs{\mathcal G_B}} = 2^{m+e}$. Since the Pauli operators in $\mathcal{G}_B$ commute with each other, we have that $\abs{\mathcal{G}_B}\leq 2^n$. Since $A$ is an $m$-qubit system, $\mathcal{G}_A\leq 4^m$. Thus, $0\leq e\leq \min\{m, n\}$.

To count the full-weight elements of $\mathcal G_A$, consider the Pauli operators acting on the first qubit. Define
\begin{equation}
\begin{aligned}
\mathcal G_1 &= \{[P]:[P\otimes Q]\in\mathcal G_A\text{ for some } Q\in \mathrm{P}_{m-1}\},\\
\mathcal G_{2:m} &= \{[Q]:[I\otimes Q]\in\mathcal G_A\}.
\end{aligned}
\end{equation}
Since $\mathcal G_1$ is a single-qubit Pauli subgroup, $\abs{\mathcal G_1}=2^{u_1}$ for some $u_1\in\{0,1,2\}$. For each $[P]\in\mathcal G_1$, the corresponding Pauli operators on the remaining $n-1$ qubits form a coset of $\mathcal G_{2:m}$ and therefore have the same cardinality. Hence,
\begin{equation}
\abs{\mathcal G_A}=2^{u_1}\abs{\mathcal G_{2:m}}.
\end{equation}
Repeating this decomposition for $\mathcal{G}_{2:m}$ instead of $\mathcal{G}_A$ and its successive subgroups gives
\begin{equation}
\abs{\mathcal G_A}=\prod_{j=1}^m2^{u_j}=2^{m+e},\quad
\sum_{j=1}^m u_j=m+e,
\end{equation}
where $u_j$ is the number of independent Pauli operators on $j$-th qubit for the successive subgroups. Then for the whole group $\mathcal{G}_A$, the Pauli operator on the $j$-th qubit has only $2^{u_j}$ choices conditional on fixing Pauli operators on the first $j-1$ qubits. The number of non-identity Pauli operators is at most $\min\{2^{u_j},3\}$. Thus,
\begin{equation}
\abs{\left\{s:[P_s]\in\mathcal G_A\right\}} \leq\prod_{j=1}^m\min\{2^{u_j},3\}.
\end{equation}
Set $b = \abs{\{j, u_j = 1\}}$ and $c = \abs{\{j, u_j = 2\}}$. Then, $b+2c = m+e$, $b+c\leq m$, $c\geq e$, and
\begin{equation}
\abs{\left\{s:[P_s]\in\mathcal G_A\right\}} \leq 2^b 3^c \leq 2^{m-e}3^e.
\end{equation}

Substituting this count and $\abs{\mathcal G_B}=2^{n-e}$ into the preceding distinguishability bound gives
\begin{equation}\label{eq:feedback-fixed-combination}
\begin{aligned}
D_{\Cl}(\Omega_0^{(m,n)},\Omega_1^{(m,n)})
&\leq 3^{-m-n/2}\max_{0\leq e\leq\min\{m,n\}}2^{(n-e)/2}2^{m-e}3^e\\
&= \left(\frac{2}{3}\right)^{m+n/2}\left(\frac{3}{2\sqrt{2}}\right)^{\min\{m,n\}},
\end{aligned}
\end{equation}
This proves the non-adaptive upper bound in Eq.~\eqref{eq:feedback-three-way}.

For the lower bound, we construct a non-adaptive Clifford measurement attaining the upper-bound scaling. First, measure the system $F$ in the computational basis to obtain $s$. Let $e_M=\min\{m,n\}$, and pair the first $e_M$ qubits of $A$ with the first $e_M$ qubits of $B$. On each pair, perform a Bell measurement. For any Bell state $\ket{\Phi_z}$ and $P_{s_j}\in\{X,Y,Z\}$, we have
\begin{equation}\label{eq:feedback-Bell-overlap}
\abs{\bra{\Phi_z}P_{s_j}\otimes h\ket{\Phi_z}}=\frac{1}{\sqrt{3}}.
\end{equation}
Indeed, the expectations of $XX$, $YY$, and $ZZ$ in a Bell state are all $\pm 1$, while those of $XY$, $XZ$, and other Pauli products with different local Pauli operators vanish. Thus, every Bell measurement outcome contributes the same absolute value $1/\sqrt{3}$, and its sign can be determined from $s_j$ and the Bell measurement outcome $z$.

When $m=n$, the Bell measurements cover all qubits of $AB$. For each outcome $(s,z_1,\ldots,z_n)$, we have
\begin{equation}
\abs{\tr\left[\bigotimes_{j=1}^n\ketbra{\Phi_{z_j}}(P_s\otimes h^{\otimes n})\right]}=3^{-n/2}.
\end{equation}
Substituting into Eq.~\eqref{eq:feedback-fixed-syndrome-bias} gives
\begin{equation}
D_{\Cl}\big(\Omega_0^{(n,n)},\Omega_1^{(n,n)}\big)\geq 3^{-n/2}.
\end{equation}
The Bell measurement attains the upper bound exactly.

For $m<n$, we measure the remaining $n-m$ qubits of $B$ in a fixed syndrome basis $\{\Pi_x\}_x$. Since the Bell measurements contribute $3^{-m/2}$ for every $s$, the summation over $s$ cancels the factor $3^{-m}$. Substituting this measurement into Eq.~\eqref{eq:feedback-fixed-syndrome-bias} gives
\begin{equation}
\begin{split}
D_{\Cl}\big(\Omega_0^{(m,n)},\Omega_1^{(m,n)}\big) &\geq \frac{3^{-m/2}}{2^{n-m}}\max_{\{\Pi_x\}}\sum_x\abs{\tr\left[\Pi_x h^{\otimes(n-m)}\right]}\\
&=3^{-m/2}D_{\Cl}\big(\rho_0^{(n-m)},\rho_1^{(n-m)}\big)\\
&\geq\frac{1}{2}\,3^{-m/2}\left(\frac23\right)^{(n-m)/2},
\end{split}
\end{equation}
where the last line uses the result of Proposition~\ref{prop:nonadaptive}.

For $m>n$, the remaining $m-n$ qubits of $A$ are measured in a fixed syndrome basis $\{\Pi_x\}_x$, together with the computational-basis measurement of their corresponding system $F$. The Bell measurements contribute $3^{-n/2}$, while the remaining Pauli operators $P_s$ are averaged over $\{X,Y,Z\}^{m-n}$. Combining with Eq.~\eqref{eq:flagnonadaptive} in Theorem~\ref{thm:nonadptive}, we obtain
\begin{equation}
\begin{aligned}
D_{\Cl}\big(\Omega_0^{(m,n)},\Omega_1^{(m,n)}\big) &\geq\frac{3^{-n/2}}{3^{m-n}2^{m-n}}\max_{\{\Pi_x\}}\sum_{s,x}\abs{\tr(\Pi_xP_s)}\\
&=3^{-n/2}D_{\Cl}\big(\sigma_0^{(m-n)},\sigma_1^{(m-n)}\big)\\
&\geq\frac12\,3^{-n/2}\left(\frac23\right)^{m-n}.
\end{aligned}
\end{equation}

Combining all three cases above, we have
\begin{equation}
D_{\Cl}\big(\Omega_0^{(m,n)},\Omega_1^{(m,n)}\big)\geq \frac{1}{2}\left(\frac{2}{3}\right)^{m+n/2}\left(\frac{3}{2\sqrt{2}}\right)^{\min\{m,n\}}.
\end{equation}
\end{proof}

For the choice $m=n$, $D_{\Cl}\big(\Omega_0^{(n,n)},\Omega_1^{(n,n)}\big) = 3^{-n/2}$. The total number of qubits is $N = 4n$. We have that
\begin{equation}\label{eq:feedback-exponential-ratios}
\frac{D_{\SO}\big(\Omega_0^{(n,n)},\Omega_1^{(n,n)}\big)}{D_{\Cl}\big(\Omega_0^{(n,n)},\Omega_1^{(n,n)}\big)} \geq 2^{n/2} = 2^{N/8}, \quad
\frac{D\big(\Omega_0^{(n,n)},\Omega_1^{(n,n)}\big)}{D_{\SO}\big(\Omega_0^{(n,n)},\Omega_1^{(n,n)}\big)} \geq \left(\frac{9}{8}\right)^{n/4} = \left(\frac{9}{8}\right)^{N/16}.
\end{equation}
Both separations are exponentially large in the total number of qubits. This establishes a strict hierarchy among three measurements in stabilizer state discrimination tasks.

\subsection{Magic-assisted discrimination and the adaptivity--magic tradeoff}\label{sec:magic-assisted}



We now consider the extension of previous results by allowing magic states to assist the discrimination. We define the $\tau$-assisted distinguishability under Clifford adaptive circuits as
\begin{equation}\label{eq:tauSOdistance}
D_{\SO}(\rho_0,\rho_1\mid\tau) = D_{\SO}(\rho_0\otimes \tau,\rho_1\otimes \tau),
\end{equation}
where $\{E_y^{\mathcal{A}}\}_y$ is a POVM realized by stabilizer operation $\mathcal{A}$. By triangle inequality, one can bound $D_{\SO}(\rho_0,\rho_1\mid\tau)$ with $D_{\SO}(\rho_0,\rho_1)$ and the robustness of magic of $\tau$~\cite{Howard2017RoM}, which is defined as
\begin{equation}\label{eq:RoM-def}
\RoM(\tau) = \min \left\{ \sum_j|q_j|: \tau=\sum_jq_j\sigma_j,\quad\sigma_j\in\operatorname{conv}({\mathrm{STAB}})\right\}.
\end{equation}
Here, $\operatorname{conv}({\mathrm{STAB}})$ denotes the stabilizer polytope, which contains all mixed stabilizer states. With the decomposition of $\tau$ achieving the minimum in Eq.~\eqref{eq:RoM-def}, we have that
\begin{equation}
\begin{split}
D_{\SO}(\rho_0,\rho_1\mid\tau) &\leq  \max_{\mathcal{A}\in\SO} \sum_{j} \abs{q_j}\frac{1}{2} \sum_y\abs{\tr\left[E_y^{\mathcal{A}}\left((\rho_0-\rho_1)\otimes\sigma_j\right)\right]}\\
&\leq \sum_{j}\abs{q_j}\max_{\mathcal{A}\in\SO} \frac{1}{2} \sum_y\abs{\tr\left[E_y^{\mathcal{A}}\left((\rho_0-\rho_1)\otimes\sigma_j\right)\right]}\\
&= \sum_{j}\abs{q_j}D_{\SO}(\rho_0,\rho_1)\\
&= \RoM(\tau) D_{\SO}(\rho_0,\rho_1).
\end{split}
\end{equation}
In the third line, we use the fact that $\sigma_j$ is a mixed stabilizer state and does not help increase distinguishability under stabilizer operations. Similarly, one can define the $\tau$-assisted distinguishability under Clifford non-adaptive circuits as
\begin{equation}\label{eq:tauCldistance}
D_{\Cl}(\rho_0,\rho_1\mid\tau) = D_{\Cl}(\rho_0\otimes \tau,\rho_1\otimes \tau),
\end{equation}
and by the same argument we have that
\begin{equation}
D_{\Cl}(\rho_0,\rho_1\mid\tau) \leq \RoM(\tau) D_{\Cl}(\rho_0,\rho_1).
\end{equation}
The results are summarized in the following lemma.
\begin{lemma}[Magic-assisted Clifford distinguishability]\label{lem:magic-assisted}
For every quantum state $\tau$ with robustness of magic $\RoM(\tau)$,
\begin{align}
\label{eq:RoM-amplification}D_{\SO}(\rho_0,\rho_1\mid\tau) &\leq \min\left\{1, \RoM(\tau) D_{\SO}(\rho_0,\rho_1)\right\};\\
\label{eq:RoM-amplification-nonadaptive}D_{\Cl}(\rho_0,\rho_1\mid\tau) &\leq \min\left\{1, \RoM(\tau) D_{\Cl}(\rho_0,\rho_1)\right\}.
\end{align}
\end{lemma}


We now compare the non-Clifford resources required to distinguish $\Omega_0^{(m,n)}$ and $\Omega_1^{(m,n)}$ with constant distinguishability for non-adaptive and adaptive Clifford measurements. Theorem~\ref{thm:feedback-separation} gives $D_{\Cl}\big(\Omega_0^{(m,n)},\Omega_1^{(m,n)}\big) = \exp(-\Theta(m+n))$ and $D_{\SO}\big(\Omega_0^{(m,n)},\Omega_1^{(m,n)}\big) = \exp(-\Theta(n))$. For the standard $T$-state injection, using the result that $\RoM\big(\ketbra{T^{\otimes t}}\big)\leq 2^{t/2}$~\cite{Howard2017RoM}, achieving constant distinguishability requires $\Omega(m+n)$ and $\Omega(n)$ $T$ states for non-adaptive and adaptive Clifford measurements, respectively. Equivalently, for a Clifford+$T$ circuit model, this implies $\Omega(m+n)$ and $\Omega(n)$ $T$-gate lower bounds. We also show this scaling is tight through an explicit construction. This leads to the following theorem.

\begin{theorem}[Feedback--magic tradeoff]\label{thm:feedback-magic}
The number of $T$ gates required for constant distinguishability of $\big\{\Omega_0^{(m,n)}, \Omega_1^{(m,n)}\big\}$ for non-adaptive and adaptive Clifford measurements is given by
\begin{equation}\label{eq:feedback-optimal-costs}
t_{\mathrm{n}}(m,n) = \Theta(m+n), \qquad t_{\mathrm{a}}(m,n) = \Theta(n),
\end{equation}
respectively. The adaptive upper bound requires only one round of classical feedback.
\end{theorem}

\begin{proof}[Proof of Theorem~\ref{thm:feedback-magic}]
The lower bounds were established above. For the upper bounds, we first construct a non-adaptive measurement of $\rho_b^{(n)}$ using $O(n)$ $T$ gates to achieve constant distinguishability, which will be used in both strategies.

Let $\cos\theta=1/\sqrt{3}$ and define
\begin{equation}
U_T = e^{i\theta Y/2}e^{i\pi Z/8}, \quad U_T h U_T^{\dagger} = Z.
\end{equation}
Thus, applying $U_T^{\otimes n}$ to $\rho_b^{(n)} = 2^{-n} \left[ I+(-1)^b h^{\otimes n} \right]$ and measuring in the computational basis recovers $b$ as the parity of the measurement outcomes. Note that $e^{i\pi Z/8}=e^{i\pi/8}T^\dagger$ and $e^{i\theta Y/2} = (SH)e^{i\theta Z/2}(HS^\dagger)$. Up to Clifford gates, the transformation $U_T^{\otimes n}$ consists of $n$ $T^{\dagger}$ gates and the parallel rotation $(e^{i\theta Z/2})^{\otimes n}$. Since
\begin{equation}
(e^{i\theta Z/2})^{\otimes n}\ket{x} = e^{in\theta/2}e^{-i\theta\abs{x}}\ket{x},
\end{equation}
we can implement the rotations $(e^{i\theta Z/2})^{\otimes n}$ by reversibly computing the Hamming weight $\abs{x}$, applying $L=\lceil\log_2(n+1)\rceil$ single-qubit phase rotations according to the binary representation of $\abs{x}$, and uncomputing the Hamming weight~\cite{Gidney2018halvingcostof,Kivlichan2020improvedfault}. The Hamming-weight computation uses $O(n)$ $T$ gates and $O(n)$ ancillas initialized in $\ket{0}$~\cite{Kivlichan2020improvedfault}. Performing the uncomputation by reversing the computation circuit~\cite{Gidney2018halvingcostof} preserves these resource scalings and requires no intermediate measurements or classical feedback. For the $L$ single-qubit phase rotations, each rotation $R$ can be approximated within operator norm difference $\varepsilon$ by a Clifford+$T$ circuit using $O(\log(1/\varepsilon))$ $T$ gates~\cite{ross2016optimalancillafreecliffordtapproximation,Kliuchnikov2023shorterquantum}. That is, the approximating unitary $\widetilde{R}$ satisfies that $\Vert\widetilde{R}-R\Vert_{\mathrm{op}} \leq \varepsilon$. The corresponding unitary channels satisfy
\begin{equation}
\Vert\widetilde{\mathcal R}-\mathcal R\Vert_{\diamond}
\leq 2\Vert\widetilde R-R\Vert_{\mathrm{op}}
\leq 2\varepsilon.
\end{equation}
Since only the $L = \lceil\log_2(n+1)\rceil$ phase rotations are approximate, replacing them one at a time bounds the diamond-norm error of the full circuit by $2L\varepsilon$. For a target error $\delta\in(0,1)$, we therefore choose $\varepsilon = \delta/(2L)$. The $L$ rotations then use
\begin{equation}
O\left(L\log\frac{2L}{\delta}\right)
= O\left(\log n\log\frac{\log n}{\delta}\right)
\end{equation}
$T$ gates in total. Including the Hamming weight computation, uncomputation, and the $n$ $T^{\dagger}$ gates, the non-adaptive implementation of $U_T^{\otimes n}$ therefore uses
\begin{equation}
O\left(n+\log n\log\frac{\log n}{\delta}\right)
\end{equation}
$T$ gates. For any fixed $\delta\in(0,1)$, the rotation-synthesis cost is $O(\log n\log\log n)=o(n)$, and the total cost is $O(n)$. Thus, $O(n)$ $T$ gates achieve constant distinguishability of $\rho_b^{(n)}$.

Now we discuss the required non-Clifford resources to distinguish $\{\Omega_0^{(m,n)}, \Omega_1^{(m,n)}\}$. Recall that $\Omega_b^{(m,n)}$ encodes $b$ as the parity of the labels of $\sigma^{(m)}$ and $\rho^{(n)}$. For adaptive strategies, we first measure the system $F$ in the computational basis to obtain $s$, and then measure the $j$-th qubit of $A$ in the Pauli basis $P_{s_j}$. This perfectly recovers the label of $\sigma^{(m)}$ using one round of classical feedback without any $T$ gates. For the system $B$, we use the above parallel rotation to get the label of $\rho^{(n)}$ and achieve constant distinguishability with $t = O(n)$ $T$ gates. Then,
\begin{equation}
t_{\mathrm{a}}(m,n) = O(n).
\end{equation}
Note that the measurement on systems $A$ and $B$ can be implemented simultaneously, so only one round of classical feedback is necessary.

For the non-adaptive strategy, the remaining task is to bound the number of $T$ gates required to distinguish $\sigma_0^{(m)}$ and $\sigma_1^{(m)}$. To distinguish these two states, we apply a controlled unitary operation to transform different Pauli operators $P_s$ into $Z^{\otimes m}$ so that the label can be obtained by computational-basis measurements. Recall that each $P_{s_j}$ is specified by two bits $(u,v)$, where $10$, $11$, and $01$ correspond to $X$, $Y$, and $Z$, respectively. The controlled unitary operation satisfies
\begin{equation}
U\ket{uv}\ket{\psi} = \ket{uv}H^u(S^{\dagger})^v\ket{\psi}.
\end{equation}
For the three values of $(u,v)$, the transformations are $H$, $HS^{\dagger}$, and $S^{\dagger}$, which transform $X$, $Y$, and $Z$ measurements into computational-basis measurements, respectively.

This transformation consists of a controlled-$S^{\dagger}$ followed by a controlled-$H$ gate. They admit the Clifford+$T$ decompositions
\begin{equation}
\begin{aligned}
\mathrm{C}(S^{\dagger}) &= (T^{\dagger}\otimes T^{\dagger})\mathrm{CNOT}(I\otimes T)\mathrm{CNOT},\\
\mathrm{C}(H) &= (I\otimes V)\mathrm{CZ}(I\otimes V^{\dagger}),
\end{aligned}
\end{equation}
where $V=e^{-i\pi Y/8}$ is Clifford-equivalent to a $T$ gate up to global phase and satisfies $VZV^{\dagger}=H$. Thus, controlled-$S^{\dagger}$ and controlled-$H$ require three and two $T$ gates, respectively. In total, $5m$ $T$ gates suffice to realize this basis transformation and make non-adaptive Clifford measurement read the label of $\sigma^{(m)}$.

Combining the two non-adaptive measurements gives
\begin{equation}
t_{\mathrm{n}}(m,n) = O(m+n).
\end{equation}
Together with the lower bounds in the main text, this proves Theorem~\ref{thm:feedback-magic}.
\end{proof}

In particular, choosing $m=n^r$ with $r > 1$ gives the total number of qubits $N=3n^r+n$. Then,
\begin{equation}\label{eq:feedback-square-root-cost}
t_{\mathrm{n}} = \Theta(N), \qquad t_{\mathrm{a}} = \Theta(N^{1/r}).
\end{equation}
Thus, one round of classical feedback reduces the optimal non-Clifford cost from linear to sublinear scaling in the total number of qubits.

\section{Applications}
In this section, we show two applications of our results. The separation between adaptive stabilizer operations and general operations can be utilized to certify a device's magic resources with mixed stabilizer states. Furthermore, one can extend the one-bit encoding protocol discussed above to a multiple-bit and constant-rate encoding. This allows one to hide extensive classical messages against low-magic devices. Throughout this section, we take $n\geq 2$ to be even. For odd $n$, the encoding state is changed into $\widetilde{\rho}_b^{(n)} = \rho_b^{(n-1)} \otimes\ketbra{0}$.

\subsection{Quantitative magic certification with stabilizer states}\label{sec:magic-certification}
Based on Theorem~\ref{thm:mainadaptive} and Lemma~\ref{lem:magic-assisted}, for the data hiding states $\{\rho_0^{(n)}, \rho_1^{(n)}\}$ in Eq.~\eqref{eq:mainstates} we have
\begin{equation}\label{eq:RoM-H-bound}
D_{\SO}\left(\rho_0^{(n)},\rho_1^{(n)}\middle|\tau\right) \leq \min\left\{1,\, \RoM(\tau)\left(\frac{8}{9}\right)^{n/4}\right\}.
\end{equation}
Hence, only if the assisted state $\tau$ satisfies $\RoM(\tau) = \exp(\Theta(n))$, can the constructed data hiding states have a constant distinguishability under Clifford adaptive circuits. This equivalently requires $\Omega(n)$ magic $T$ states since $\RoM\big(\ketbra{T^{\otimes t}}\big)\leq 2^{t/2}$~\cite{Howard2017RoM}. For $\rho_0^{(n)}$ and $\rho_1^{(n)}$, the lower bound can be roughly calculated as $t\geq \frac{n}{2}\log_2(\frac{9}{8})\approx 0.085n$.

We now adapt the verification protocol of Kwon~\cite{kwon2026testingnonstabilizernessstabilizerstates} to yield quantitative lower bounds on the amount of magic in a device. Specifically, in each trial, a verifier samples a uniformly random bit $b\in\{0,1\}$ and prepares the $n$-qubit probe state $\rho_b^{(n)}$ from Eq.~\eqref{eq:mainstates}. By Eq.~\eqref{eq:nwstates}, this requires only classical randomness and two-qubit stabilizer-state preparations: the verifier samples $x\in\F_2^{n/2}$ uniformly subject to $x_1+\cdots+x_{n/2}=b$ and prepares $\bigotimes_{j=1}^{n/2}\omega_{x_j}$ by sampling from the pure stabilizer decompositions of $\omega_0$ and $\omega_1$. Only the quantum register is sent to the device while $b$ and $x$ remain private. The device returns a guess $\widehat{b}$, and every trial is counted toward the success probability, with any abort treated as an incorrect answer.

Let $p_{\rm test} = \frac{1}{2}\sum_{b=0}^1\Pr(\widehat{b}=b|b)$ be the device's average success probability. Suppose that all non-Clifford resources available to the device are supplied through an input-independent state $\tau$, and that the remaining processing belongs to $\SO$. Equation~\eqref{eq:RoM-H-bound} gives
\begin{equation}\label{eq:certification-score}
2p_{\rm test}-1 \leq D_{\SO}(\rho_0^{(n)},\rho_1^{(n)}\mid\tau) \leq \min\left\{1,\RoM(\tau)\left(\frac{8}{9}\right)^{n/4}\right\}.
\end{equation}
Consequently, a positive bias $\nu = 2p_{\rm test}-1$ implies
\begin{equation}\label{eq:certification-robustness}
\log_2\RoM(\tau) \geq \frac{n}{4}\log_2\frac{9}{8} + \log_2\nu.
\end{equation}
A constant bias therefore certifies a linear logarithmic robustness of magic, although the verifier's probe states contain no magic. More generally, a device with $\RoM(\tau)\leq R_0$ cannot exceed success probability $\frac{1}{2}[1+\min\{1,R_0\left(\frac{8}{9}\right)^{n/4}\}]$. This provides a family of tests indexed by the resource budget $R_0$, rather than only a test of whether the device lies outside $\SO$.

Meanwhile, as discussed in the proof of Theorem~\ref{thm:feedback-magic}, $O(n)$ $T$ gates suffice to achieve any constant distinguishability $\nu$ of $\{\rho_0^{(n)}, \rho_1^{(n)}\}$ for non-adaptive Clifford+$T$ circuits. Thus, the linear-scaling certification is tight.

\subsection{Multiple-bit data hiding against low-magic devices}\label{sec:low-magic-hiding}
We first extend the one-bit data hiding protocol with $\{\rho_0^{(n)}, \rho_1^{(n)}\}$ to multiple bits using a good classical linear code. For simplicity, here we set $n' = n/2$ for even $n$.

Particularly, we choose a $[n'\ k\ d]$ code with $k = \Theta(n') = \Theta(n)$ and $d = \Theta(n') = \Theta(n)$. The generator matrix and the parity check are denoted as $G$ and $H$, respectively. Hence, $G\in \F_2^{n'\times k}$, $H\in \F_2^{n'\times (n'-k)}$, and $H^TG = 0$. The code space is spanned by the column vectors of $G$,
\begin{equation}
\mathcal{C} = \{G\lambda: \lambda\in\F_2^k\}\subseteq\F_2^{n'}.
\end{equation}
Since the code has distance $d$, we have that $G\lambda \neq 0\Rightarrow |G\lambda|\geq d$.

Now we define $2^k$ orthogonal mixed stabilizer states by viewing $G$ as a parity check matrix. For any $u\in \F_2^k$, define
\begin{equation}\label{eq:codedstates}
\rho_u = 2^{k-n'}\sum_{\substack{x\in\F_2^{n'}\\
G^Tx=u}}\omega_{x_1}\otimes\cdots\otimes\omega_{x_{n'}}.
\end{equation}
Clearly, $\rho_u$ can be prepared by first choosing message $u\in \F_2^k$, and then sample $x\in\F_2^{n'}$ uniformly subject to $G^Tx=u$ and prepare $\bigotimes_{j=1}^{n'}\omega_{x_j}$. The matrix $G$ can be public, while the message $u$ and preparation record $x$ remain private.

Since $\omega_0\omega_1 = 0$, and different affine subspaces $\{x:G^Tx=u\}$ are disjoint for different $u$, we have that if $u\neq v$, then
\begin{equation}
\rho_u\rho_v=0.
\end{equation}
Thus, the $2^k$ states $\{\rho_u, u\in \F_2^k\}$ are mutually orthogonal and perfectly distinguishable under a generic POVM. To evaluate the distinguishability under Clifford adaptive circuits, we evaluate the difference between two encoding states. Using $\omega_{x} = \frac{1}{4}(II+(-1)^x h^{\otimes 2})$, we have that
\begin{equation}
\rho_u = 2^{k-n'}4^{-n'}\sum_{\substack{x\in\F_2^{n'}\\
G^Tx=u}}\sum_{y\in \F_2^{n'}} (-1)^{x\cdot y} (h^{\otimes 2})^{\otimes y},
\end{equation}
where
\begin{equation}
(h^{\otimes 2})^{\otimes y} = \bigotimes_{i=1}^{n'} (h^{\otimes 2})^{y_i}.
\end{equation}
Note that $G^TH = 0$. Then $\mathcal{S}_u = \{x\in \F_2^{n'}, G^T x = u\} = \{H\lambda + x_u:\lambda\in \F_2^{n'-k}\}$, where $x_u$ is one of the solutions satisfying $G^T x_u = u$. Then,
\begin{equation}
\sum_{\substack{x\in\F_2^{n'}\\
G^Tx=u}}(-1)^{x\cdot y} = (-1)^{x_u\cdot y}\sum_{\lambda\in \F_2^{n'-k}}(-1)^{H\lambda\cdot y} = 2^{n'-k} (-1)^{x_u\cdot y} \delta(y\in \mathcal{C}).
\end{equation}
Thus,
\begin{equation}
\begin{split}
\rho_u &= 4^{-n'}\sum_{y\in \mathcal{C}} (-1)^{x_u\cdot y} (h^{\otimes 2})^{\otimes y}\\
&= 4^{-n'}\sum_{\lambda\in \F_2^k} (-1)^{x_u\cdot G\lambda} (h^{\otimes 2})^{\otimes G\lambda}\\
&= 4^{-n'}\sum_{\lambda\in \F_2^k} (-1)^{\lambda\cdot u} (h^{\otimes 2})^{\otimes G\lambda}.
\end{split}
\end{equation}
For $u\neq v$,
\begin{equation}\label{eq:codediff}
\begin{split}
\frac{1}{2}\left(\rho_u-\rho_v\right) &= 4^{-n'}\sum_{\substack{\lambda\in\F_2^k\\\lambda\cdot(u+v)=1}}(-1)^{\lambda\cdot u}(h^{\otimes 2})^{\otimes G\lambda}\\
&= 2^{-n}\sum_{\substack{\lambda\in\F_2^k\\\lambda\cdot(u+v)=1}}(-1)^{\lambda\cdot u}(h^{\otimes 2})^{\otimes G\lambda}.
\end{split}
\end{equation}
Since $\lambda$ cannot be $0^k$, $\abs{G\lambda}\geq d$. Following the argument in Section~\ref{sc:hstatehiding}, using Eq.~\eqref{eq:hdecompose} and Lemma~\ref{lem:CliffordDistinguish}, we can obtain that, for any $t$,
\begin{equation}
\max_{\ket{\psi_i}\in \mathcal{A}^{(t)}} 2^{-t}\sum_{i=1}^{2^t} \abs{\bra{\psi_i} h^{\otimes t} \ket{\psi_i}}\leq \left(\frac{8}{9}\right)^{t/4}.
\end{equation}
Here, $\mathcal{A}^{(t)}$ represents all adaptive rank-one stabilizer bases acting on $t$-qubit system. Note that
\begin{equation}
D_{\SO_n}(X) = \max_{\mathcal{A}\in\SO_n}\frac{1}{2} \sum_y\abs{\tr\left[E_y^{\mathcal{A}}(X)\right]}.
\end{equation}
We have that
\begin{equation}
D_{\SO_n}(X_t\otimes \frac{I^{\otimes (n-t)}}{2^{n-t}}) = D_{\SO_t}(X_t),
\end{equation}
since the additional ancillary state $\frac{I^{\otimes (n-t)}}{2^{n-t}}$ is a mixed stabilizer state, and the partial trace $\tr_{\Bar{t}}(E_y \frac{I^{\otimes (n-t)}}{2^{n-t}})$ maintains a stabilizer operation if $E_y$ is a POVM realized by stabilizer operation. Then
\begin{equation}
\max_{\ket{\psi_i}\in \mathcal{A}^{(n)}} 2^{-n}\sum_{i=1}^{2^n} \abs{\bra{\psi_i} h^{\otimes t}\otimes I^{\otimes (n-t)} \ket{\psi_i}}\leq \max_{\ket{\psi_i}\in \mathcal{A}^{(t)}} 2^{-t}\sum_{i=1}^{2^t} \abs{\bra{\psi_i} h^{\otimes t} \ket{\psi_i}}\leq \left(\frac{8}{9}\right)^{t/4}.
\end{equation}
Thus,
\begin{equation}
\max_{\ket{\psi_i}\in \mathcal{A}^{(n)}}2^{-n}\sum_i \abs{\bra{\psi_i} (h^{\otimes 2})^{\otimes G\lambda} \ket{\psi_i}}\leq \left(\frac{8}{9}\right)^{|G\lambda|/2}\leq \left(\frac{8}{9}\right)^{d/2}.
\end{equation}
Using the triangle inequality, for $u\neq v\in \F_2^k$, we obtain that
\begin{equation}\label{eq:codebound}
D_{\SO}(\rho_u,\rho_v)\leq \sum_{\substack{\lambda\in\F_2^k\\\lambda\cdot(u+v)=1}}\left(\frac{8}{9}\right)^{d/2} = 2^{k-1}\left(\frac{8}{9}\right)^{d/2}.
\end{equation}
Writing $k = rn'$ and $d = \delta n'$, where $r$ and $\delta$ are the relative encoding rate and relative code distance, respectively. The $D_{\SO}(\rho_u,\rho_v)$ is upper bounded by
\begin{equation}
D_{\SO}(\rho_u,\rho_v)\leq 2^{rn'-1-\frac{\delta n'}{2}\log_2(\frac{9}{8})} < 2^{-(\frac{\delta}{2}\log_2(\frac{9}{8}) - r)n'} = 2^{-(\frac{\delta}{2}\log_2(\frac{9}{8}) - r)\frac{n}{2}}.
\end{equation}
Thus, the pairwise distance between $\{\rho_u\}$ can be exponentially small in $n$ as long as the encoding rate and relative code distance satisfy
\begin{equation}
r < \frac{\delta}{2}\log_2(\frac{9}{8}).
\end{equation}
Such codes exist with both $r = \Theta(1)$ and $\delta = \Theta(1)$. By the Gilbert-Varshamov bound, for any fixed $0<\delta<1/2$, there exist asymptotic families of binary linear codes with rate $r < 1-H_2(\delta)$. Hence, one can choose a constant $\delta$ such that $\frac{\delta}{2}\log_2\frac{9}{8} < 1-H_2(\delta)$, then choose $r < \frac{\delta}{2}\log_2\frac{9}{8}$. This gives a required classical linear code. In summary, there exist $2^{\Theta(n)}$ mutually orthogonal mixed stabilizer states whose pairwise adaptive-Clifford distinguishability is exponentially small in $n$.

When allowing magic states for assistance, using Lemma~\ref{lem:magic-assisted}, we have that
\begin{equation}\label{eq:RoMcodebound}
D_{\SO}(\rho_u,\rho_v\mid\tau)\leq \min\left\{1, \RoM(\tau)2^{k-1}\left(\frac{8}{9}\right)^{d/2}\right\}.
\end{equation}
Moreover, when the input has $L$ independent and identical copies, the low-magic device may perform an arbitrary joint adaptive stabilizer protocol on all $L$ copies. In this case, we have that
\begin{equation}
\rho_u^{\otimes L}-\rho_v^{\otimes L} = \sum_{j=1}^{L} \rho_u^{\otimes(j-1)} \otimes(\rho_u-\rho_v) \otimes\rho_v^{\otimes(L-j)}.
\end{equation}
\begin{equation}\label{eq:SOsubadditivity}
\begin{split}
D_{\SO}(\rho_u^{\otimes L},\rho_v^{\otimes L}\mid\tau)&= \max_{\mathcal{A}\in\SO}\frac{1}{2}\sum_y \abs{ \tr\left[ E_y^{\mathcal{A}} \left( (\rho_u^{\otimes L}-\rho_v^{\otimes L})\otimes\tau \right) \right] }\\
&\leq\sum_{j=1}^{L}\max_{\mathcal{A}\in\SO}\frac{1}{2}\sum_y\abs{\tr\left[E_y^{\mathcal{A}}\left(\rho_u^{\otimes(j-1)}\otimes(\rho_u-\rho_v)\otimes\rho_v^{\otimes(L-j)}\otimes\tau\right)\right]}\\
&= \sum_{j=1}^{L} D_{\SO}(\rho_u,\rho_v\mid\rho_u^{\otimes(j-1)}\otimes\rho_v^{\otimes(L-j)}\otimes\tau)\\
&=L D_{\SO}(\rho_u,\rho_v\mid\tau).
\end{split}
\end{equation}
The last line utilizes the fact that $\rho_u$ and $\rho_v$ are both stabilizer states. Hence, for every $u\neq v$,
\begin{equation}\label{eq:hiding-multiple-copies}
D_{\SO}(\rho_u^{\otimes L},\rho_v^{\otimes L}\mid\tau) \leq \epsilon_{\mathcal C}(L,\tau) \coloneqq \min\left\{1,L\RoM(\tau)2^{k-1}\left(\frac{8}{9}\right)^{d/2}\right\}.
\end{equation}

To bound the total information leakage of this data hiding protocol, let $U$ denote the message with any prior $p(u)$ and let $Y$ be the classical outcome obtained by the adversary. Equation~\eqref{eq:hiding-multiple-copies} bounds the pairwise total variation distance between its conditional output distributions $p(y|u)$. The classical strong data-processing inequality~\cite{polyanskiy2020samplecomplexitypopulationrecovery} gives
\begin{equation}\label{eq:hiding-information}
\begin{split}
I(U:Y) &\leq H(U)\max_{u,v}\frac{1}{2}\sum_y\abs{p(y|u)-p(y|v)}\\
&\leq H(U)D_{\SO}(\rho_u^{\otimes L},\rho_v^{\otimes L}\mid\tau)\\
&\leq k\epsilon_{\mathcal C}(L,\tau),
\end{split}
\end{equation}
where $H(U)$ is the Shannon entropy of the encoding message ensemble. Since the bound holds for measurement outcome $Y$, it also bounds the accessible mutual information after the adversary implements arbitrary classical postprocessing to $Y$ due to the data-processing inequality.

For fixed code rate $r=k/m>0$ and relative distance $\delta=d/m$ satisfying $r<\frac{\delta}{2}\log_2\frac{9}{8}$, both the pairwise distinguishability and accessible mutual information are exponentially small in $n$ whenever $\log_2 L+\log_2\RoM(\tau)=o(n)$. In particular, a supply of $t$ standard $T$ states has robustness at most $2^{t/2}$~\cite{Howard2017RoM}, so $\mathrm{poly}(n)$ many copies remain secure against joint adversarial readout with a total budget of $t=o(n)$ $T$ states and no other magic resource. Thus, a linear number of classical bits can remain inaccessible to low-magic devices even when they collectively process many independently prepared copies of the encoding.

\section{Discussion and outlook}
In this work, we establish exponential separations among non-adaptive stabilizer, adaptive stabilizer, and general measurements using pairs of mixed stabilizer states. We show that adaptive strategy enables perfect discrimination of a pair of states whose non-adaptive stabilizer distinguishability is exponentially small, while a second construction hides information even from arbitrary adaptive stabilizer operations. We can combine these two constructions to give a single family of orthogonal mixed stabilizer states with exponentially separated distinguishability under the three measurement classes. These results show that the resources required to prepare a state can differ substantially from those needed to access the information it carries.

We further quantify how adaptivity and magic contribute to discrimination. It turns out that ancillary magic states amplify distinguishability by at most their robustness of magic. This yields lower bounds on the resources required for constant discrimination bias. For the combined state family $\Omega_b^{(m,n)}$, the optimal $T$-gate costs (for constant discrimination bias) are $\Theta(m+n)$ without feedback and $\Theta(n)$ with feedback, and the adaptive upper bound requires only one round of classical feedback. Thus, when $m$ grows faster than $n$, feedback reduces the optimal magic cost from linear to sublinear in the total number of qubits. The same bounds allow magic-free probes to certify a device's magic resources quantitatively. By integrating classical coding, we also obtain a constant-rate encoding of classical information whose accessible information remains exponentially small under joint adaptive stabilizer measurements on polynomially many copies, even with a total supply of $o(n)$ $T$ gates.

Several questions remain open. A first technical question is to determine the optimal adaptive distinguishability of the hiding states $\rho_b^{(n)}$. Closing the gap between $(2/3)^{n/2}$ (the non-adaptive bound) and $(8/9)^{n/4}$ (the adaptive bound) in Eq.~\eqref{eq:mainbound} would determine whether adaptivity improves the exponential decay rate attained by non-adaptive measurements. Sharper bounds would also strengthen finite-size magic certificates and improve the achievable rates of the multiple-bit construction. A related question is how the largest ratio of unrestricted to adaptive stabilizer distinguishability scales with $n$ over all pairs of orthogonal mixed stabilizer states and whether it can beat $(9/8)^{n/4}$. With multiple copies, our upper bound grows at most linearly in the copy number. It remains to determine when this linear dependence is tight and whether collective adaptive stabilizer measurements can outperform separate measurements as the system size and ancillary magic budget vary.

Finally, it is natural, and more intriguing that it appears at first glance, to study noise-tolerant implementations of these protocols. Encoding the hiding states into a stabilizer code preserves the ideal adaptive hiding bounds, since the encoding and decoding use only stabilizer operations. Stochastic Pauli noise likewise cannot increase distinguishability under adaptive stabilizer operations, although it can reduce the information available to an unrestricted receiver. A useful next step is to identify explicit noise regimes in which stabilizer error correction retains reliable logical readout while preserving the bounds against low-magic measurements. For coherent errors, such an analysis must additionally account for any non-Clifford resources introduced by the noise or recovery.

\section*{Acknowledgements}
This work was initiated while GL was visiting Centrum Wiskunde \& Informatica (CWI) and QuSoft, supported by the Tsinghua Scholarship for Overseas Graduate Studies. JH acknowledges funding from NWO through NGF.1623.23.005 and Veni.222.331. LL acknowledges financial support from the European Union (ERC StG ETQO, Grant Agreement no.\ 101165230). GL acknowledges funding support from the Turing AI Institute of Nanjing (Grant No.~TR-IIIS 002), the National Natural Science Foundation of China (Grant No.~12575023), the Quantum Science and Technology-National Science and Technology Major Project (Grants No.~2021ZD0300804 and No.~2021ZD0300702), and the CCF-QuantumCtek Superconducting Quantum Computing Special Cooperation Program (Grant No.~CCF-QC2025005). \\
\noindent \textbf{AI use statement}: GPT5.6 Pro derived an initial version of Lemma~\ref{lem:CliffordDistinguish}. The results were subsequently improved and humanized by the authors. For the remaining results, the authors first established the proofs and then used AI assistance to simplify the arguments or improve their presentation. The authors checked all AI-assisted content and take full responsibility for the manuscript.

\bibliographystyle{unsrtnat}
\bibliography{bibMagic}

\end{document}